\ifx\XeTeXversion\undefined\pdfoutput=1\fi
\documentclass[11pt]{article}

\ifx\XeTeXversion\undefined
  \usepackage[T1]{fontenc}
  \usepackage[utf8]{inputenc}
\fi
\usepackage[margin=0.92in]{geometry}
\usepackage{microtype}
\usepackage{amsmath,amssymb,amsfonts}
\usepackage{booktabs}
\usepackage{multirow}
\usepackage{array}
\usepackage{graphicx}
\usepackage{xcolor}
\usepackage{enumitem}
\usepackage[numbers,sort&compress]{natbib}
\definecolor{linkblue}{HTML}{1D4ED8}
\usepackage[colorlinks=true,linkcolor=linkblue,citecolor=linkblue,urlcolor=linkblue]{hyperref}

\newcolumntype{L}[1]{>{\raggedright\arraybackslash}p{#1}}

\title{\textbf{Beyond Observational Pretraining: Predicting Single-Cell Genetic Perturbations Across Contexts, Unseen Genes, and Combinations with Theorema-Cell-1}}

\author{
  \textbf{Filip Dousek}\quad \textbf{Hynek Walner}\quad \textbf{Viliam Elischer}\quad \textbf{Giulia Veluscek}\\[3pt]
  Theorema AI\thanks{Correspondence: \texttt{filip@theorema.ai}, \texttt{hynek@theorema.ai}, \texttt{viliam.elischer@theorema.ai}, \texttt{giulia@theorema.ai}. Source code, splits, and receipts (\texttt{CC BY-NC-SA 4.0}, non-commercial research): \url{https://github.com/TheoremaAI/theorema-cell-1}; pre-fitted \texttt{safetensors} weights and prior pack: \url{https://huggingface.co/TheoremaAI/theorema-cell-1}.}
}
\date{December 2026}

\begin{document}
\maketitle

\begin{abstract}
\noindent
Can transcriptional responses to genetic perturbations be predicted without large-scale observational pretraining? We introduce \textbf{Theorema-Cell-1}, a CPU-based framework that combines measured perturbation responses with curated molecular annotations to predict responses across partially screened cell lines, unseen target genes, multigene combinations, and entirely unscreened cellular contexts. Across four partially screened human cell lines, Theorema-Cell-1 predicts $1{,}657$ held-out perturbation responses with a mean Pearson $\Delta$ of $0.546$ versus $0.377$ for rescored Arc Institute \texttt{State}, winning $88$ of $92$ Holm-corrected metric-by-line comparisons with four inconclusive results and zero significant losses. All four cross-context predictors fit in $33.2\,\mathrm{s}$ total on two CPU threads ($162.6\,\mathrm{s}$ including strictly nested 5-fold reliability calibration). When only unperturbed controls are available from the target cell line, Theorema-Cell-1 outperforms \texttt{State SE-600M} across all four held-out cell lines ($0.395$ vs.\ $0.355$ on matched targets). On unseen target genes, perturbation-centered correlations exceed published \texttt{Zo-1} results across all four \texttt{Systema} screens, including when Gene Ontology annotations are restricted to records dated prior to 2019. For two-gene perturbations, the gain over single-gene addition is largest when one partner is unseen ($0.764$ vs.\ $0.728$) and small when both responses are measured ($0.916$ vs.\ $0.914$). These results demonstrate that measured perturbation responses and curated biological knowledge support competitive generalization across four prediction regimes without large-scale observational pretraining.
\end{abstract}

\section{Introduction}

A perturbation screen is necessarily incomplete. A gene may have been perturbed in one cell line but not another, a combination may remain untested despite measurements of both individual perturbations, or an entire cellular context may lack perturbation data. Each setting requires generalization from a different source of experimental or biological information \citep{bunne2024virtual,replogle2022mapping}.

Recent virtual-cell foundation models approach these tasks by scaling neural pretraining over massive transcriptomic corpora \citep{theodoris2023geneformer,cui2024scgpt,hao2024scfoundation}: Arc Institute's \texttt{State} pairs a 600M-parameter observational State Embedding (\texttt{SE-600M}, pretrained on 167M cells) with a State Transition transformer \citep{adduri2026state}, Xaira's \texttt{X-Cell} trains a 55M diffusion language model on 25.6M perturbed cells \citep{wang2026xcell}, and Google DeepMind's \texttt{CellGemma-E4B} adapts Gemma~4 E4B (${\sim}4.5\mathrm{B}$ active / $8\mathrm{B}$ total parameters) across $>564\mathrm{M}$ single-cell profiles \citep{cellgemma2026}.

Systematic benchmark audits have questioned whether observational scale drives causal perturbation accuracy. \citet{ahlmann2025linear} showed that regularized linear models match or outperform five single-cell foundation models and \texttt{GEARS} \citep{roohani2024gears} on unseen perturbations, consistent with zero-shot representation limits found by \citet{kedzierska2025zero}. \citet{vinastorne2025systema} showed that control-referenced Pearson $\Delta$ is inflated by shared perturbation-versus-control shifts, introducing perturbation-centered $\Delta_{\mathrm{pert}}$ and \texttt{CentroidAcc}. Most recently, \citet{brilli2026zo1} showed in \texttt{Zo-1} that closed-form kernel retrieval and reduced-rank ridge outperform \texttt{State} on $86/92$ single-cell cross-context tests and prior deep models on \texttt{Systema} $\Delta_{\mathrm{pert}}$ in seconds on a CPU. What remained open is whether large observational pretraining is still needed where simple baselines previously trailed or went untested: \emph{transfer into a completely unscreened cell line} from target control cells alone, \emph{multigene combinations}, and \emph{single-cell differential-expression recovery} without neural generative decoders.

\begin{table}[!ht]
\centering
\footnotesize
\setlength{\tabcolsep}{4.0pt}
\caption{\textbf{Four genetic perturbation prediction regimes evaluated in Theorema-Cell-1.} Throughout, a \emph{donor} denotes another screened cell line contributing perturbation measurements (not a human participant), $\mathcal{R}_c$ denotes training perturbations measured in target cell line $c$, and $\mathbf{c}_c$ denotes the unperturbed non-targeting control mean in $c$.}
\label{tab:tasks}
\vspace{3pt}
\begin{tabular}{@{}L{0.19\textwidth}L{0.18\textwidth}L{0.34\textwidth}L{0.23\textwidth}@{}}
\toprule
\textbf{Prediction Regime} & \textbf{Withheld at Test} & \textbf{Information Available for Query $(c,p)$} & \textbf{Evaluation Suites} \\
\midrule
\textbf{I. Cross-context transport} & Perturbation $p$ in partially screened line $c$ & $\mathcal{R}_c$ on $900$--$1{,}014$ other genes in $c$; $\boldsymbol{\delta}(d,p)$ in donor lines $d \neq c$ where measured ($0$--$3$ donors) & Replogle--Nadig 4-line B3 ($1{,}657$ queries, $552$ genes) \\
\addlinespace[2pt]
\textbf{II. Unseen single-gene} & Gene $p$ across all cell lines & $\mathcal{R}_c$ on other genes $p' \neq p$ in $c$; 7-channel curated molecular priors for $p$ & \texttt{Systema} ($4$ screens) + 4-line Replogle pure unseen \\
\addlinespace[2pt]
\textbf{III. Combinatorial ($A+B$)} & Two-gene pair $(A,B)$ in line $c$ & Measured singles ($2$, $1$, or $0$ of $\{A,B\}$) + training pairs in $\mathcal{R}_c$; 7-channel priors for unseen partner(s) & \texttt{Norman} \texttt{CRISPRa} ($3$ seeds: both, one, or neither seen) \\
\addlinespace[2pt]
\textbf{IV. Zero-shot cell context} & \emph{All} perturbations in target line $c$ & Target control cells $\mathbf{c}_c$ \emph{only}; $\boldsymbol{\delta}(d,p)$ and $\mathbf{c}_d$ from donor cell lines $d \neq c$ & Replogle 4-line zero-shot ($5{,}486$ gene--line pairs) \\
\bottomrule
\end{tabular}
\end{table}

\begin{figure}[!t]
  \centering
  \includegraphics[width=\textwidth]{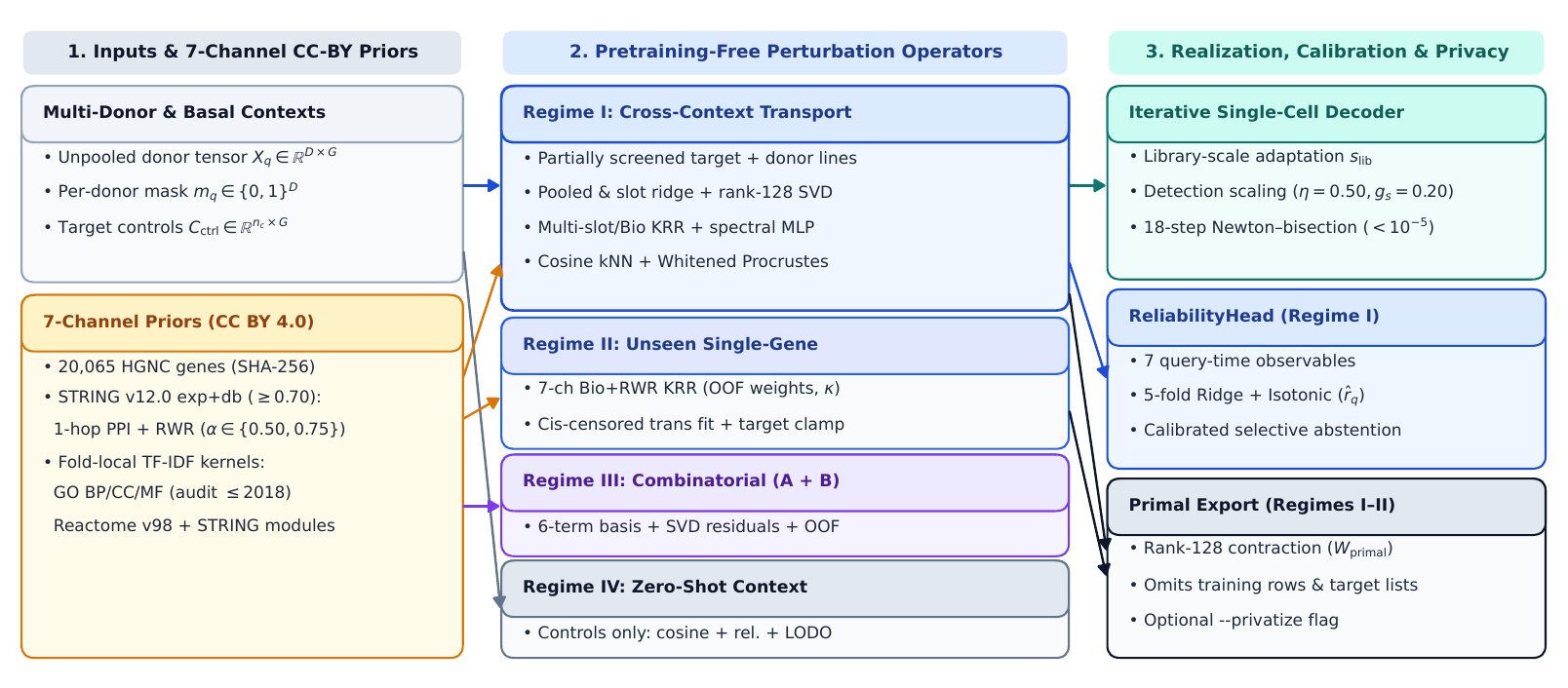}
  \caption{\textbf{Architecture of Theorema-Cell-1 across four genetic perturbation regimes.} \textbf{(1)} Unpooled donor-line perturbation tensors, target non-targeting control cells, and SHA-256-pinned 7-channel curated priors (\texttt{CC BY 4.0}/\texttt{CC0}) feed \textbf{(2)} four regime-specific closed-form and spectral operators, followed by \textbf{(3)} an iterative Poisson-inspired mean-matching decoder, strictly nested 5-fold isotonic reliability calibration (Regime~I), and optional rank-reduced primal export (Regimes~I--II).}
  \label{fig:arch}
\end{figure}

Table~\ref{tab:tasks} organizes the four prediction problems by which entries of the $(\text{cell line } c, \text{perturbation } p)$ matrix are observed at prediction time. Notably, Regime~I (\emph{cross-context transport}) predicts withheld knockdowns inside a \emph{partially screened} target line, whereas Regime~IV (\emph{zero-shot context transfer}) withholds the entire target screen and observes only unperturbed target control cells. We introduce \textbf{Theorema-Cell-1} (Figure~\ref{fig:arch}) across all four regimes:
\begin{enumerate}[leftmargin=1.6em,itemsep=1.5pt,topsep=2pt]
  \item \textbf{Partially screened cross-context transport and iterative single-cell decoding (\S\ref{sec:transport}, \S\ref{sec:decoder}, \S\ref{sec:b3}):} Keeping donor cell lines unpooled across linear, kernel, spectral, and Procrustes views, paired with an iterative Poisson-inspired mean-matching decoder, reaches $0.546$ Pearson $\Delta$ and $0.260$ \texttt{Overlap@N} on the four-line Replogle--Nadig benchmark (\texttt{B3}), winning $88/92$ Holm-corrected tests ($90/92$ raw, zero losses; $33.2\,\mathrm{s}$ total predictor fit on two CPU threads, $162.6\,\mathrm{s}$ with nested 5-fold calibration) against rescored \texttt{State} and outperforming matched local \texttt{Zo-1} ($0.541$ vs.\ $0.519$) on the preprint \texttt{X\_hvg} 2,000-gene panel.
  \item \textbf{Unseen target genes via multi-hop network diffusion and \emph{cis}-censored fitting (\S\ref{sec:priors}, \S\ref{sec:unseen}, \S\ref{sec:systema}):} Propagating perturbations across all three Gene Ontology aspects, Reactome, and multi-hop Random Walk with Restart (\texttt{RWR}) on curated \texttt{STRING} networks, while censoring direct on-target (\emph{cis}) CRISPR guide entries during \emph{trans} fitting, exceeds published \texttt{Zo-1} $\Delta_{\mathrm{pert}}$ across all four \texttt{Systema} screens (including under a $\le \text{2018-12-31}$ GO cutoff) and reduces spurious self-knockdown effects in co-complex predictions.
  \item \textbf{Two-gene combinations across seen and unseen partners (\S\ref{sec:combo_method}, \S\ref{sec:combo_results}):} Combining a nonlinear interaction basis and low-rank SVD residuals with out-of-fold (\texttt{OOF}) unseen-partner predictions lifts \texttt{Norman} CRISPRa correlation when one partner is unseen ($0.764 \pm 0.023$ vs.\ $0.728 \pm 0.034$ additive), while confirming that single-gene addition nearly matches the full model's condition-mean correlation when both partners are measured ($0.916$ vs.\ $0.914$).
  \item \textbf{Zero-shot transfer to unscreened cell lines without pretraining (\S\ref{sec:zeroshot_method}, \S\ref{sec:zeroshot}):} Combining control-profile similarity, cross-donor gene reliability, and a Leave-One-Donor-Out (\texttt{LODO}) ridge denoiser reaches $0.395$ under nested leave-one-line-out cross-validation (\texttt{LOLO-CV}), outperforming \texttt{State SE-600M} ($0.355$, released scores on matched targets) across all four held-out cell lines using target controls alone.
\end{enumerate}

\section{Related Work}

\textbf{Pretrained transcriptomic foundation models.} Single-cell transformers such as \texttt{Geneformer} \citep{theodoris2023geneformer}, \texttt{scGPT} \citep{cui2024scgpt}, and \texttt{scFoundation} \citep{hao2024scfoundation} pretrain on tens of millions of observational profiles before perturbation fine-tuning. Recent perturbation-focused architectures scale further across observational and interventional corpora, including \texttt{State} \citep{adduri2026state}, \texttt{X-Cell} \citep{wang2026xcell}, and gene-native autoregressive \texttt{CellGemma-E4B} \citep{cellgemma2026}.

\textbf{Graph propagation, linear baselines, and retrieval operators.} \texttt{GEARS} \citep{roohani2024gears} propagates Gene Ontology graph embeddings for unseen and combinatorial edits, while \citet{ahlmann2025linear} and \citet{vinastorne2025systema} showed that linear models over functional annotations match or exceed deep architectures once systematic screen variation is accounted for. \citet{brilli2026zo1} showed in \texttt{Zo-1} that kernel retrieval plus reduced-rank ridge sets strong CPU baselines on cross-context and single-gene tasks, using a neural flow head for single-cell generation and power-damped basal ratios for zero-shot transfer. Random Walk with Restart (\texttt{RWR} / Personalized PageRank) \citep{page1999pagerank,hofree2013network} is a classical multi-hop smoother in network biology.

\textbf{Contemporaneous perturbation-transfer efforts.} Parallel work explores related response-transfer mechanisms across distinct datasets and protocols, including the \href{https://github.com/Illumina/CellularAI}{Illumina Virtual Cell Challenge implementation} (cross-context response transfer with separate direct-target treatment), \href{https://huggingface.co/tahoebio/Rhaister}{Rhaister} (ridge regression over measured response profiles), \href{https://arxiv.org/abs/2612.12026}{Mukhtarov et al.} (multi-view kernel ridge, per-gene ridge, and small neural models), and \href{https://arxiv.org/abs/2611.37414}{RELAY} (multi-source biological kernel transfer). Because these studies differ in targets, feature panels, and evaluation protocols, we do not rank their published numbers directly against ours. Theorema-Cell-1 integrates unpooled multi-donor geometry, \emph{cis}-censored multi-hop kernels, donor-only \texttt{LODO} zero-shot transfer, combinatorial epistasis, and iterative single-cell realization under one unified CPU suite.

\section{Evaluation Design, Metrics, and Methodological Controls}
\label{sec:protocol}

\subsection{Evaluation Metrics and Comparator Taxonomy}
\label{sec:metrics}

Let $\bar{\mathbf{x}}(c, p) \in \mathbb{R}^G$ denote the condition-mean \texttt{log1p}-CP10K (counts per $10{,}000$ UMIs) expression vector of perturbation $p$ in cell line $c$, $\mathbf{c}_c$ the non-targeting control mean in $c$, and $\boldsymbol{\delta}(c, p) = \bar{\mathbf{x}}(c, p) - \mathbf{c}_c$ the true transcriptional shift. Given predicted mean $\hat{\boldsymbol{\mu}}_q$ and shift $\hat{\boldsymbol{\delta}}_q = \hat{\boldsymbol{\mu}}_q - \mathbf{c}_c$:
\begin{itemize}[leftmargin=1.6em,itemsep=1.5pt,topsep=1pt]
  \item \textbf{Control-referenced vs.\ perturbation-centered accuracy:} \emph{Pearson $\Delta$} computes $r(\hat{\boldsymbol{\delta}}_q, \boldsymbol{\delta}_q)$ across all evaluated genes ($\Delta_{20}$ restricts to the top-20 control-referenced differentially expressed [DE] genes). Because different knockdowns in a screen share a non-specific perturbation response, \texttt{Systema} \citep{vinastorne2025systema} subtracts the training perturbation centroid $\bar{\boldsymbol{\mu}}_{\mathrm{tr}}$ to form \emph{Pearson $\Delta_{\mathrm{pert}} = r(\hat{\boldsymbol{\mu}}_q - \bar{\boldsymbol{\mu}}_{\mathrm{tr}},\, \bar{\mathbf{x}}_q - \bar{\boldsymbol{\mu}}_{\mathrm{tr}})$} ($\Delta_{20,\mathrm{pert}}$ on top-20 DEs). For \emph{\texttt{CentroidAcc}}, predictions for each test gene are first averaged across seeds; \texttt{CentroidAcc} then measures the fraction of alternative observed perturbation centroids that are farther in Euclidean distance from this prediction than the correct observed centroid is, averaged across test genes (chance $= 0.50$; the candidate pool includes eligible training conditions and, for the secondary \texttt{Norman} evaluation, combinatorial perturbations). Cross-context \texttt{B3}, \texttt{Norman} combinations, and zero-shot suites report Pearson $\Delta$ for direct comparability with \texttt{cell-eval}, \texttt{State}, \texttt{Zo-1}, \texttt{X-Cell}, and \texttt{CellGemma-E4B}.
  \item \textbf{Single-cell differential expression (\texttt{cell-eval v0.8.2}):} On \texttt{B3}, generated single-cell populations are scored against real cells across $23$ official metrics (listed in Appendix~\ref{app:hyperparams}). Condition-mean metrics include Pearson $\Delta$ and \emph{MSE $\Delta$}, while differential-expression metrics call significant DE genes via two-sided Wilcoxon rank-sum tests ($\mathrm{FDR} < 0.05$) to compute log-fold-change rank correlation (\emph{DE Spear.}), sign agreement (\emph{Direction}), top-$N$ real/predicted DE overlap (\emph{\texttt{Overlap@N}}, defined as intersection size divided by $N$, where $N$ is the count of significant real DE genes), and significant gene recovery (\emph{DE Recall}).
  \item \textbf{Four comparator tiers and two 2,000-gene panels:} Throughout Section~\ref{sec:results}, external comparators are tagged as \textbf{(i)~rescored} (released predictions evaluated through the identical local pipeline: \texttt{State} on \texttt{B3}), \textbf{(ii)~matched local} (locally implemented baselines evaluated on identical inputs: \texttt{Zo-1} closed-form ridge on pseudobulks, \texttt{Zo-1} Eq.~11 on zero-shot, single-gene addition $\boldsymbol{\delta}_A + \boldsymbol{\delta}_B$, Mean Shift), \textbf{(iii)~released scores (matched targets)} (released per-perturbation metrics averaged over matched targets: \texttt{State SE-600M} and \texttt{X\_hvg} on zero-shot), and \textbf{(iv)~published ref.} (results quoted from the original publication: \texttt{Zo-1} single-cell \texttt{B3} and \texttt{Systema}, \texttt{X-Cell 55M} HepG2 pseudobulk, \texttt{CellGemma-E4B} micro-pseudobulk). We also distinguish two 2,000-gene evaluation panels: the \textbf{\texttt{B3} 2,000-gene panel} follows the released \texttt{State} evaluation gene ordering (Tables~\ref{tab:b3_main}, \ref{tab:decoder_ablation}, \ref{tab:pure_unseen_4line}), while the \textbf{preprint \texttt{X\_hvg} 2,000-gene panel} uses the upstream \texttt{X\_hvg} representation (Tables~\ref{tab:b3_parity}, \ref{tab:zeroshot}); the two panels share $1{,}850$ of $2{,}000$ genes and are evaluated separately.
\end{itemize}

\subsection{Methodological Controls and Provenance}

All experiments enforce five controls (provenance summary in Table~\ref{tab:provenance}):
\begin{enumerate}[leftmargin=1.6em,itemsep=1.5pt,topsep=1pt]
  \item \textbf{Fixed hyperparameter design vs.\ within-split fitting (G1):} Architectural grids and single-cell decoder constants ($\eta = 0.50, g_s = 0.20$) were chosen once on HepG2 5-fold out-of-fold (\texttt{OOF}) training data ($0/380$ test overlap) and held fixed across K562, RPE1, Jurkat, and all \texttt{Systema} and \texttt{Norman} datasets (Appendix~\ref{app:hyperparams}), while ridge, kernel, and stacking weights are fitted strictly inside each training split.
  \item \textbf{License-clean priors and GO temporal sensitivity audit (G2):} In \texttt{STRING v12.0} \citep{szklarczyk2023string}, we retain only \texttt{experimental} and curated complex/pathway \texttt{database} edges ($\ge 0.70$), excluding \texttt{textmining}, \texttt{coexpression}, \texttt{neighborhood}, \texttt{fusion}, \texttt{cooccurrence}, non-commercial \texttt{CORUM}, and \texttt{X-Atlas/Orion}. Because post-2018 Gene Ontology curation could reflect recent CRISPR screens (whereas \texttt{STRING v12.0} and \texttt{Reactome v98} lack per-edge timestamps), we perform a temporal sensitivity audit restricting all three GO aspects (\texttt{BP}, \texttt{CC}, \texttt{MF}) in \texttt{EBI GOA v249} to GAF dates $\le \text{2018-12-31}$ ($55{,}265$ BP / $42{,}535$ CC / $30{,}284$ MF gene--term pairs).
  \item \textbf{Control-only HVG selection and split hygiene (G3):} On genome-wide \texttt{Systema} screens (\texttt{RPE1}, \texttt{K562 GWPS}), $5{,}000$ Seurat-v1 highly variable genes (\texttt{HVGs}) are selected \emph{exclusively on unperturbed control cells}, appending perturbed target-gene columns to the readout vocabulary so on-target knockdowns remain observable. On the four-line Replogle--Nadig cross-context suite (denoted \texttt{B3} after split manifests \path{splits/B3_*.json}), \texttt{train}/\texttt{val}/\texttt{test} gene partitions within each line are disjoint, while donor lines supply cross-context measurements where available (\S\ref{sec:b3} also tests donor-side exclusion).
  \item \textbf{Paired bootstrap CIs and Holm-92 multiple-testing control (G4):} On \texttt{B3}, paired per-perturbation differences against rescored \texttt{State} are resampled $B = 10{,}000$ times within each cell line across all $23$ \texttt{cell-eval} metrics ($4 \times 23 = 92$ line--metric tests). Unadjusted Wins/Losses/Inconclusive (\texttt{W/L/I}) check whether the 95\% paired bootstrap percentile interval excludes zero; Holm step-down control ($\alpha = 0.05$) \citep{holm1979simple} uses two-sided plus-one bootstrap tail probabilities $p = \min\bigl(1,\, 2(\min(k_{\le 0}, k_{\ge 0}) + 1)/(B + 1)\bigr)$, where $k_{\le 0}$ and $k_{\ge 0}$ count resampled mean improvements $\le 0$ and $\ge 0$.
  \item \textbf{Nested calibration and nested zero-shot selection (G5):} \texttt{ReliabilityHead} refits the entire transport predictor (base heads, stacking weights, and Procrustes blend) inside each outer 5-fold training complement so held-fold labels never enter their own calibration features (plus a train-only out-of-line check across cell lines); zero-shot \texttt{LODO} ridge and $2 \to 1$ \texttt{LOLO-CV} blend selection exclude the held-out target cell line from both inner targets and inner donors.
\end{enumerate}

\begin{table}[!t]
\centering
\footnotesize
\setlength{\tabcolsep}{4.0pt}
\caption{\textbf{Cryptographic provenance, licensing, and anti-leakage controls across priors and checkpoints.}}
\label{tab:provenance}
\vspace{3pt}
\begin{tabular}{@{}L{0.21\textwidth}L{0.26\textwidth}L{0.14\textwidth}L{0.33\textwidth}@{}}
\toprule
\textbf{Artifact / Channel} & \textbf{Pinned Source} & \textbf{License} & \textbf{Hygiene \& Provenance Control} \\
\midrule
Code, 8 checkpoints \& prior pack & \texttt{Theorema-Cell-1} (\texttt{src/}, \texttt{weights/}) & \texttt{CC BY-NC-SA 4.0} & Pure \texttt{float32}/\texttt{int32} \texttt{safetensors} + JSON ($0$ \texttt{pickle} files); non-commercial research \\
\addlinespace[2pt]
PPI 1-hop, modules \& \texttt{RWR} & \texttt{STRING v12.0} (\texttt{9606.protein.links}) & \texttt{CC BY 4.0} & \texttt{experimental}+\texttt{database} $\ge 0.70$ only; \texttt{textmining}/\texttt{coexpression} stripped \\
\addlinespace[2pt]
Gene Ontology (\texttt{BP}, \texttt{CC}, \texttt{MF}) & \texttt{EBI GOA v249} (\texttt{goa\_human.gaf.249}) & \texttt{CC BY 4.0} & Fold-local TF-IDF; GO temporal sensitivity audit at GAF date $\le \text{2018-12-31}$ \\
\addlinespace[2pt]
Pathway memberships & \texttt{Reactome v98} (\texttt{UniProt2Reactome}) & \texttt{CC0} / \texttt{CC BY 4.0} & SHA-256 verified; fold-local IDF \& Gram centering on $\mathcal{T}_{\mathrm{fit}}$ only \\
\addlinespace[2pt]
Perturb-seq screens & \citet{replogle2022mapping,nadig2025transcriptome,adamson2016multiplexed,norman2019exploring} & \texttt{CC BY 4.0} / GEO & \texttt{CORUM}, \texttt{X-Atlas/Orion}, and external pretrained weights excluded \\
\bottomrule
\end{tabular}
\end{table}

\section{Method: Pretraining-Free Perturbation Operators}
\label{sec:method}

Let $\psi(\mathbf{v}) \equiv \max(\mathbf{c}_c + \mathbf{v}, \mathbf{0}) - \mathbf{c}_c$ denote physical non-negativity projection of a predicted shift $\mathbf{v}$ in target context $c$. Theorema-Cell-1 fits all four cross-context predictors (excluding preprocessing and evaluation) in $33.2\,\mathrm{s}$ total on two CPU threads (Apple M4 Pro), or $162.6\,\mathrm{s}$ total when including strictly nested 5-fold reliability calibration. Individual checkpoints occupy $2.2$--$72.7\,\mathrm{MiB}$, alongside a shared $51.7\,\mathrm{MiB}$ biological prior pack. Complete hyperparameter grids and algorithmic details appear in Appendices~\ref{app:hyperparams}--\ref{app:spec}.

\subsection{Curated Molecular Priors and Multi-Hop Network Diffusion}
\label{sec:priors}

From four SHA-256-pinned archives (\texttt{STRING v12.0} \citep{szklarczyk2023string}, \texttt{EBI GOA v249} \citep{geneontology2023}, \texttt{Reactome v98} \citep{milacic2024reactome}), we compile a deterministic prior pack covering $20{,}065$ human HGNC genes across seven channels ($44.1\,\mathrm{MiB}$ \texttt{priors.safetensors} plus $7.6\,\mathrm{MiB}$ \texttt{priors\_meta.json} $= 51.7\,\mathrm{MiB}$ total):
\begin{enumerate}[leftmargin=1.6em,itemsep=1.5pt,topsep=1pt]
  \item \textbf{Five fold-local TF-IDF ontology and complex channels:} \texttt{go\_bp} ($17{,}626$ genes), \texttt{go\_cc} ($19{,}017$ genes, encoding macromolecular complexes such as cytosolic ribosome, spliceosome, and ER translocon), \texttt{go\_mf} ($18{,}275$ genes, encoding catalytic and binding activity), \texttt{reactome} ($11{,}354$ genes), and curated \texttt{STRING} 1-hop ego-modules ($s_{\mathrm{comb}} \ge 0.80$, $9{,}653$ genes). Within each training split $\mathcal{T}_{\mathrm{fit}}$, term vocabularies and inverse document frequencies are fitted strictly on $\mathcal{T}_{\mathrm{fit}}$, double-centered, and normalized by mean diagonal $\tau_m = \frac{1}{N}\operatorname{tr}(\mathbf{K}_{c,m})$ to form unit-mean-diagonal ($\operatorname{tr} = N$) Gram matrices $\widetilde{\mathbf{K}}_m$.
  \item \textbf{Two multi-hop Random Walk with Restart (\texttt{RWR}) PPI channels:} Knocking down a gene propagates across multi-subunit complexes beyond direct 1-hop binding partners. On the symmetrically normalized \texttt{STRING} ($\mathrm{exp}+\mathrm{db} \ge 0.70$) adjacency $\mathbf{S} = \mathbf{D}^{-1/2}\mathbf{W}\mathbf{D}^{-1/2}$, we compute truncated self-damped diffusion \citep{page1999pagerank,hofree2013network}:
  \begin{equation}
    \mathbf{R}(\alpha) = (1 - \alpha)\,\mathbf{I} + \sum_{t=1}^{T} (\alpha\,\mathbf{S})^t, \qquad (\alpha, T) \in \{(0.50, 18),\, (0.75, 24)\},
    \label{eq:rwr}
  \end{equation}
  retaining the top-$128$ entries ($> 10^{-6}$, including self) per gene. Square-root compression ($w^{0.5}$), row $\ell_2$-normalization, and fold-local double-centering with unit-mean-diagonal scaling yield multi-hop kernels $\widetilde{\mathbf{K}}_{\mathrm{rwr},50}$ and $\widetilde{\mathbf{K}}_{\mathrm{rwr},75}$.
\end{enumerate}

\subsection{Cross-Context Transport Across Unpooled Donor Cell Lines}
\label{sec:transport}

Different donor cell lines capture distinct lineage-specific views of pathway activity that early donor averaging washes out. Given a partially screened target line $c$ and $D$ donor lines, the transport operator keeps donor slots $\mathbf{A}_c \in \mathbb{R}^{N \times D \times G}$ unpooled across $11$ complementary base views and combines their 5-fold \texttt{OOF} predictions via convex Pearson-simplex stacking ($\mathbf{w} \in \Delta^{M-1}$ maximizing mean \texttt{OOF} Pearson $\Delta$ with $10^{-4}\|\mathbf{w} - \mathbf{1}/M\|_2^2$ regularization):
\begin{enumerate}[leftmargin=1.6em,itemsep=1.5pt,topsep=1pt]
  \item \textbf{Pooled and per-donor-slot ridge views:} Combines pooled donor ridge (per-gene diagonal shrinkage + rank-128 residual SVD ridge) with a per-donor-slot $(D \times D)$ per-gene ridge + rank-128 multi-donor SVD operator that learns lineage-specific donor weights and remains active under primal export.
  \item \textbf{Multi-slot response + 7-channel Bio/RWR kernels and spectral MLP:} Pairs double-centered linear, cosine, and Gaussian RBF donor-slot response kernels (augmented with $0.14\,\mathbf{K}_{\mathrm{bio}}$ where $\mathbf{K}_{\mathrm{bio}} = \frac{1}{7}\sum_{m=1}^7 \widetilde{\mathbf{K}}_m$) with a 7-channel biological KRR fallback head (for queries with zero measured donors) and three snapshots of a rank-128 spectral GELU residual MLP. Zero-weight dual KRR heads are omitted on save.
  \item \textbf{Cosine kNN and ZCA-whitened Procrustes alignment:} Multi-donor slot cosine kNN sits inside the convex stack (falling back to training mean $\boldsymbol{\mu}_y$ when zero donors are measured), while ZCA-whitened Orthogonal Procrustes kNN \citep{kessy2018optimal,schonemann1966generalized} refines the unit direction of the stacked prediction on queries observed in both top-2 donor lines using an \texttt{OOF}-selected weight $w_{\mathrm{inv}}$.
\end{enumerate}

\subsection{Unseen Single-Gene Perturbations via \emph{Cis}-Censored Kernel Ridge}
\label{sec:unseen}

For genes unmeasured in every cell line, 5-fold CV over $\mathcal{T}_{\mathrm{fit}}$ (using fold-local TF-IDF vocabularies) selects per-channel ridge penalties, MSE-simplex channel weights $\mathbf{w}_{\mathrm{ch}}$ forming $\mathbf{K}_w = \sum_{m=1}^7 w_{\mathrm{ch},m}\widetilde{\mathbf{K}}_m$, a joint ridge penalty $\alpha^*$, and an \texttt{OOF} Pareto residual-norm scalar $\kappa \in [1, 5]$ calibrating Euclidean centroid separation while allowing an out-of-fold correlation decrease of at most $0.006$ (Table~\ref{tab:hyperparams}):
\begin{equation}
  \hat{\boldsymbol{\delta}}_q = \psi\!\left(\boldsymbol{\mu}_{y,\mathrm{trans}} + \kappa\,\mathbf{k}_{w,q}\mathbf{B}_{\mathrm{trans}}\right),
  \label{eq:unseen_v11}
\end{equation}
where $\boldsymbol{\mu}_{y,\mathrm{trans}} \in \mathbb{R}^G$ and the dual weight matrix $\mathbf{B}_{\mathrm{trans}} \in \mathbb{R}^{N \times G}$ solve the KRR normal equations on $(\mathbf{K}_w + \alpha^*\mathbf{I}_N)$ subject to $B_{\mathrm{trans},i,j_i} = 0$ on every on-target (\emph{cis}) training entry $(i, j_i)$, followed by empirical \texttt{CRISPRi}/\texttt{CRISPRa} self-target clamping on column $j_q$ (Appendix~\ref{app:spec}, Eq.~\ref{eq:self_pert}). Because training row $i$'s self-target entry reflects direct CRISPR guide knockdown or activation rather than downstream pathway regulation, censoring $(i, j_i)$ prevents false self-perturbation sign from bleeding into co-complex \emph{trans} partners (\S\ref{sec:systema}).

\subsection{Combinatorial Perturbations and Low-Rank Epistasis}
\label{sec:combo_method}

For two-gene perturbations $(A, B)$, the model embeds a primal unseen-gene operator ($\kappa=1$) fitted on training single-gene profiles alongside 5-fold \texttt{OOF} single-gene predictions $\hat{\boldsymbol{\delta}}^{\mathrm{oof}}(g)$, fitting three regime-specific rules on training combinations (exact feature bases in Appendix~\ref{app:spec}):
\begin{itemize}[leftmargin=1.6em,itemsep=1.5pt,topsep=1pt]
  \item \textbf{Both Singles Seen (\texttt{combo\_seen2}):} Fits ridge weights over a six-term nonlinear basis ($\boldsymbol{\delta}_A + \boldsymbol{\delta}_B$, signed entrywise $\operatorname{smax}$ and $\operatorname{smin}$, $\boldsymbol{\delta}_A \odot \boldsymbol{\delta}_B$, $\bar{\boldsymbol{\delta}}_{\mathrm{single}}$, $\bar{\boldsymbol{\delta}}_{\mathrm{combo}}$) plus a 5-fold CV-regularized low-rank ($r_{\mathrm{epi}} \le 32$) SVD ridge residual over projected sum and product coordinates, modeling deviations from additive single-gene responses beyond $\boldsymbol{\delta}_A + \boldsymbol{\delta}_B$.
  \item \textbf{One Single Seen (\texttt{combo\_seen1}) \& Neither Single Seen (\texttt{combo\_seen0}):} Fits dedicated five-term ridge rules after substituting centered \texttt{OOF} unseen predictions $\hat{\boldsymbol{\delta}}^{\mathrm{oof}}(g) - \bar{\boldsymbol{\delta}}_{\mathrm{single}}$ for unobserved partner(s), matching test-time prior shrinkage without leakage.
\end{itemize}

\subsection{Zero-Shot Context Transfer from Unperturbed Controls}
\label{sec:zeroshot_method}

When zero perturbations are available in target cell line $c$ (only $\mathbf{c}_c$ is observed), the zero-shot operator blends two donor-only estimators with weight $w_{\mathrm{lodo}} \in \{0, 0.25, 0.5, 0.75, 1\}$ chosen by nested $2 \to 1$ \texttt{LOLO-CV} strictly inside the donor lines $\mathcal{D}$:
\begin{enumerate}[leftmargin=1.6em,itemsep=1.5pt,topsep=1pt]
  \item \textbf{Control-cosine basal transport with cross-donor gene reliability:} Softmax weights over centered control-profile cosine similarity ($\tau = 0.08$) combine power-damped donor shifts ($\gamma=0.5$), shrunk per gene by $\max(\bar{r}_{\mathrm{donor},g}, 0.1)^{0.5}$ where $\bar{r}_{\mathrm{donor},g}$ is gene $g$'s mean pairwise correlation across donor lines.
  \item \textbf{Leave-One-Donor-Out (\texttt{LODO}) universal ridge denoiser:} Holding out each donor line $d \in \mathcal{D}$ in turn and transporting $\mathcal{D}\setminus\{d\} \to d$ ($\gamma=0.75$), we stack all $(2 \to 1)$ donor transfer pairs and fit a per-gene diagonal + rank-128 SVD ridge operator predicting true donor shifts from transported shifts, correcting cross-line attenuation without touching target-line perturbations.
\end{enumerate}

\subsection{Iterative Single-Cell Decoding, Calibration, and Optional Primal Export}
\label{sec:decoder}

\textbf{Iterative Poisson-inspired mean-matching decoder.} Realizing single-cell populations by shifting control cells additively breaks mean conservation at zero, whereas leaving control zeros untouched ($0^{g_s}=0$) keeps $55$--$75\%$ exact zeros tied in Wilcoxon tests even on strongly regulated genes. For each test query $q$, we simulate the exact observed cell count $N_{\mathrm{cells},q}$, adapt total linear library depth from model controls to target controls via $s_{\mathrm{lib}}$ (giving $\hat{\boldsymbol{\mu}}'_q$), and scale per-gene detection probability from basal rate $p_{0,g}$ by the clipped linear fold-change $\rho_g = \operatorname{clip}\bigl(\operatorname{expm1}(\hat{\mu}'_{q,g})/\allowbreak\max(\operatorname{expm1}(\bar{C}_{\mathrm{ctrl},g}), 10^{-8}),\, 0,\, 20\bigr)$:
\begin{equation}
  p_{1,g} = 1 - (1 - p_{0,g})^{\,\rho_g^{\eta}}, \qquad \eta = 0.50.
  \label{eq:poisson_dropout}
\end{equation}
Down-regulated genes drop their smallest non-zeros to match $\operatorname{round}(N_{\mathrm{cells},q} p_{1,g})$, while up-regulated genes activate zeros around the shrunk non-zero median ($g_s = 0.20$) before an 18-step safeguarded Newton--bisection solver finds scale $a_g \ge 0$ matching $\hat{\mu}'_{q,g}$ to $< 10^{-5}$ with cell values bounded in $[0, \ln(10{,}000)]$. Setting $\eta = 0$ disables Eq.~\ref{eq:poisson_dropout} (retaining only the scarce-support saturation guard in Appendix~\ref{app:spec}).

\textbf{Reliability calibration and optional primal export.} In Regime~I, \texttt{ReliabilityHead} fits strictly nested 5-fold \texttt{OOF} ridge + monotone isotonic regression over seven prediction-time observables (norm, log-norm, specificity vs.\ training mean, observed donor fraction, pairwise donor agreement, inter-head agreement, and log \texttt{STRING} degree mass; Appendix~\ref{app:spec}) to output calibrated expected correlations $\hat{r}_q \in [-0.2, 1.0]$; Regimes~II--IV output uncalibrated norm-based ranking scores. The eight distributed checkpoints store full dual operators. For Regimes~I and II, an optional \texttt{--privatize} export projects dual kernel weights onto a rank-$r$ ($r \le 128$) SVD basis $\mathbf{M} \in \mathbb{R}^{N \times r}$ (omitting cosine/RBF/Procrustes retrieval heads in Regime~I) and contracts each double-centered linear feature map $\boldsymbol{\Phi}_{\mathrm{fit}} \in \mathbb{R}^{N \times F}$ (feature mean $\bar{\boldsymbol{\phi}}$, uncentered Gram row means $\mathbf{r}$, grand mean $\bar{g}$, mean diagonal $\tau$) algebraically into primal matrices:
\begin{equation}
  \mathbf{k}_q \mathbf{M}
  = \boldsymbol{\phi}_q \underbrace{\left(\frac{(\boldsymbol{\Phi}_{\mathrm{fit}} - \mathbf{1}_N\bar{\boldsymbol{\phi}}^\top)^\top \mathbf{M}}{\tau}\right)}_{\mathbf{W}_{\mathrm{primal}} \in \mathbb{R}^{F \times r}}
  + \underbrace{\frac{(\bar{g}\mathbf{1}_N - \mathbf{r})^\top \mathbf{M}}{\tau}}_{\mathbf{b}_{\mathrm{primal}}^\top \in \mathbb{R}^{1 \times r}}.
  \label{eq:primal_fold}
\end{equation}
While Eq.~\ref{eq:primal_fold} is exact for a fixed $\mathbf{M}$, rank-$r$ projection and retrieval-head omission make exported predictions a close approximation rather than bit-identical to dual models, removing explicit $(N_{\mathrm{fit}} \times \cdot)$ training tensors and target lists without claiming formal differential privacy.

\section{Results}
\label{sec:results}

\subsection{Partially Screened Cross-Context Transport (Replogle--Nadig \texttt{B3})}
\label{sec:b3}

\begin{figure}[!t]
  \centering
  \includegraphics[width=\textwidth]{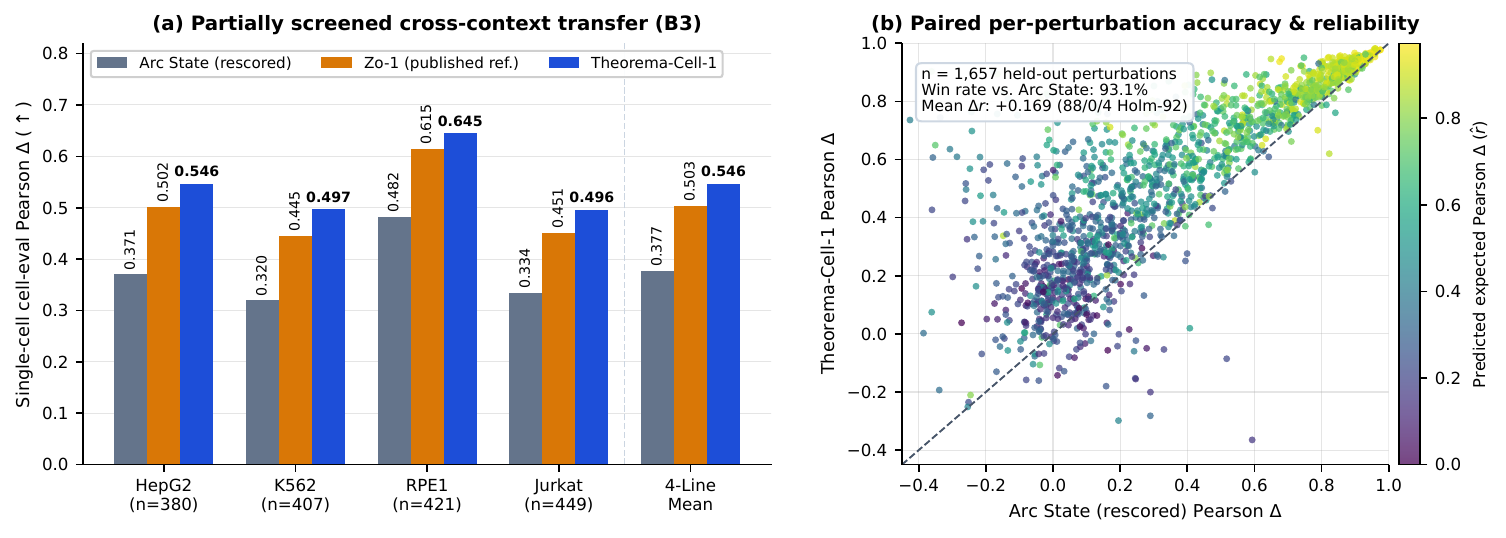}
  \caption{\textbf{Partially screened cross-context perturbation transfer (Replogle--Nadig \texttt{B3} 2,000-gene panel, $1{,}657$ queries).} \textbf{(a)} Single-cell \texttt{cell-eval v0.8.2} Pearson $\Delta$ per cell line and 4-line mean against rescored Arc \texttt{State} and published \texttt{Zo-1} reference scores. \textbf{(b)} Paired per-query Pearson $\Delta$ against rescored \texttt{State} colored by predicted reliability $\hat{r}_q$; \textbf{Theorema-Cell-1} scores higher on $1{,}542/1{,}657$ individual queries ($93.1\%$) and wins $88/92$ Holm-corrected metric-by-line comparisons ($0$ losses).}
  \label{fig:b3}
\end{figure}

Table~\ref{tab:b3_main} and Figure~\ref{fig:b3} evaluate cross-context transport on the \texttt{B3} 2,000-gene panel across $1{,}657$ held-out gene--line queries ($552$ distinct genes across four partially screened cell lines; $53$ queries have $0$ measured donor lines, $194$ have $1$, $594$ have $2$, and $816$ have $3$). Both Theorema-Cell-1 and released \texttt{State} (\texttt{X\_hvg}) predictions are scored identically through \texttt{cell-eval v0.8.2} against shared real Wilcoxon DE tables.

\begin{table}[!t]
\centering
\footnotesize
\setlength{\tabcolsep}{3.4pt}
\caption{\textbf{Single-cell cross-context transport across four partially screened cell lines (Replogle--Nadig \texttt{B3} 2,000-gene panel, \texttt{cell-eval v0.8.2}).} \texttt{State} is rescored through the identical evaluator; \texttt{Zo-1} values are published references \citep{brilli2026zo1}. \texttt{W/L/I} counts Wins/Losses/Inconclusive for \textbf{Theorema-Cell-1} vs.\ rescored \texttt{State} across all $23$ \texttt{cell-eval} metrics per line ($90/0/2$ raw 95\% bootstrap CI; \textbf{88/0/4} Holm-corrected across all $92$ line--metric tests).}
\label{tab:b3_main}
\vspace{3pt}
\resizebox{\textwidth}{!}{%
\begin{tabular}{@{}llccccccc@{}}
\toprule
\textbf{Line ($n$)} & \textbf{Model (Tier)} & \textbf{W/L/I (Holm)} & \textbf{Pearson $\Delta \uparrow$} & \textbf{DE Spear.\ $\uparrow$} & \textbf{Dir.\ $\uparrow$} & \textbf{Ov@$N \uparrow$} & \textbf{DE Rec.\ $\uparrow$} & \textbf{MSE $\Delta \downarrow$} \\
\midrule
\multirow{3}{*}{HepG2 ($380$)}
  & \textbf{Theorema-Cell-1} & \textbf{23/0/0 (22/0/1)} & \textbf{0.546} & \textbf{0.751} & \textbf{0.942} & \textbf{0.248} & \textbf{0.362} & \textbf{0.0052} \\
  & \texttt{Zo-1} (pub.\ ref.) & --- & 0.502 & 0.710 & 0.916 & \textbf{0.248} & 0.361 & 0.0056 \\
  & \texttt{State} (rescored) & --- & 0.371 & 0.504 & 0.774 & 0.147 & 0.213 & 0.0073 \\
\midrule
\multirow{3}{*}{K562 ($407$)}
  & \textbf{Theorema-Cell-1} & \textbf{23/0/0 (23/0/0)} & \textbf{0.497} & \textbf{0.753} & \textbf{0.915} & \textbf{0.243} & 0.334 & \textbf{0.0029} \\
  & \texttt{Zo-1} (pub.\ ref.) & --- & 0.445 & 0.715 & 0.897 & \textbf{0.243} & \textbf{0.348} & 0.0031 \\
  & \texttt{State} (rescored) & --- & 0.320 & 0.490 & 0.748 & 0.106 & 0.159 & 0.0039 \\
\midrule
\multirow{3}{*}{RPE1 ($421$)}
  & \textbf{Theorema-Cell-1} & \textbf{21/0/2 (20/0/3)} & \textbf{0.645} & \textbf{0.760} & \textbf{0.897} & \textbf{0.324} & \textbf{0.398} & \textbf{0.0065} \\
  & \texttt{Zo-1} (pub.\ ref.) & --- & 0.615 & 0.722 & 0.879 & 0.286 & 0.383 & 0.0073 \\
  & \texttt{State} (rescored) & --- & 0.482 & 0.536 & 0.770 & 0.255 & 0.371 & 0.0106 \\
\midrule
\multirow{3}{*}{Jurkat ($449$)}
  & \textbf{Theorema-Cell-1} & \textbf{23/0/0 (23/0/0)} & \textbf{0.496} & \textbf{0.634} & \textbf{0.907} & 0.225 & 0.287 & \textbf{0.0048} \\
  & \texttt{Zo-1} (pub.\ ref.) & --- & 0.451 & 0.600 & 0.888 & \textbf{0.239} & \textbf{0.324} & 0.0051 \\
  & \texttt{State} (rescored) & --- & 0.334 & 0.371 & 0.736 & 0.118 & 0.159 & 0.0066 \\
\midrule
\multirow{3}{*}{\textbf{4-Line Mean}}
  & \textbf{Theorema-Cell-1} & \textbf{90/0/2 (88/0/4)} & \textbf{0.546} & \textbf{0.724} & \textbf{0.915} & \textbf{0.260} & 0.345 & \textbf{0.0049} \\
  & \texttt{Zo-1} (pub.\ ref.) & 86/2/4 (83/1/8) & 0.503 & 0.687 & 0.895 & 0.254 & \textbf{0.354} & 0.0053 \\
  & \texttt{State} (rescored) & --- & 0.377 & 0.475 & 0.757 & 0.156 & 0.225 & 0.0071 \\
\bottomrule
\end{tabular}%
}
\end{table}

Theorema-Cell-1 reaches $0.546$ 4-line mean Pearson $\Delta$ vs.\ $0.377$ for rescored \texttt{State} ($+0.169$ mean gain; paired 95\% bootstrap CIs: $+0.176\,[0.155, 0.197]$ on HepG2, $+0.177\,[0.163, 0.191]$ on K562, $+0.163\,[0.137, 0.189]$ on RPE1, and $+0.162\,[0.148, 0.176]$ on Jurkat) and $+0.043$ above \texttt{Zo-1}'s published $0.503$. Theorema-Cell-1 outperformed \texttt{State} on $1{,}542$ of $1{,}657$ queries ($93.1\%$). Across $92$ metric--line tests, wins/losses/inconclusive were $90/0/2$ before and $88/0/4$ after Holm correction. On two CPU threads (Apple M4 Pro), fitting all four predictors took $33.2\,\mathrm{s}$ in total, or $162.6\,\mathrm{s}$ including nested 5-fold reliability calibration. Both times exclude preprocessing and evaluation. On DE Recall, our unshrunk control pool trails published \texttt{Zo-1} by $0.009$ in 4-line mean ($0.345$ vs.\ $0.354$, driven by Jurkat $0.287$).

\begin{table}[!t]
\centering
\footnotesize
\setlength{\tabcolsep}{3.8pt}
\caption{\textbf{Matched preprint \texttt{X\_hvg} 2,000-gene panel pseudobulk comparison and donor-exclusion check (Pearson $\Delta \uparrow$).} Local baselines share identical arrays; \texttt{X-Cell 55M} is a published HepG2 pseudobulk reference \citep{wang2026xcell}.}
\label{tab:b3_parity}
\vspace{3pt}
\resizebox{\textwidth}{!}{%
\begin{tabular}{@{}lccccc@{}}
\toprule
\textbf{Model / Split Protocol} & \textbf{HepG2 ($380$)} & \textbf{K562 ($407$)} & \textbf{RPE1 ($421$)} & \textbf{Jurkat ($449$)} & \textbf{Mean} \\
\midrule
\texttt{Zo-1} closed-form pooled ridge (matched local, \texttt{train}) & 0.526 & 0.466 & 0.609 & 0.477 & 0.519 \\
\textbf{Theorema-Cell-1} (\texttt{--privatize} primal export, \texttt{train}) & 0.542 & 0.491 & 0.629 & 0.496 & 0.539 \\
\textbf{Theorema-Cell-1} full (\texttt{train}) & \textbf{0.543} & \textbf{0.493} & \textbf{0.631} & \textbf{0.498} & \textbf{0.541} \\
\midrule
Donor-exclusion sensitivity$^\dagger$ (matched \texttt{Zo-1} / \textbf{Ours}) & 0.525 / \textbf{0.542} & 0.466 / \textbf{0.493} & 0.609 / \textbf{0.631} & 0.477 / \textbf{0.498} & 0.519 / \textbf{0.541} \\
Full fit (\texttt{train}+\texttt{val}: matched \texttt{Zo-1} / \textbf{Ours}) & 0.528 / \textbf{0.545} & 0.468 / \textbf{0.496} & 0.610 / \textbf{0.633} & 0.478 / \textbf{0.501} & 0.521 / \textbf{0.544} \\
Xaira \texttt{X-Cell 55M} (pub.\ ref., Table~B7) & 0.514 & --- & --- & --- & --- \\
\bottomrule
\multicolumn{6}{@{}l}{\scriptsize $^\dagger$Excludes target \texttt{val} genes (plus $52$ randomly subsampled HepG2 \texttt{train} genes, leaving $848$) from donor lookup tables.}\\
\end{tabular}%
}
\end{table}

On the matched preprint \texttt{X\_hvg} 2,000-gene panel (Table~\ref{tab:b3_parity}), \texttt{OOF} multi-view stacking + Procrustes kNN lifts 4-line mean Pearson $\Delta$ from $0.519$ (matched local \texttt{Zo-1} closed-form ridge) to $0.541$ ($0.544$ on \texttt{train}+\texttt{val}), exceeding \texttt{X-Cell 55M}'s published HepG2 pseudobulk score ($0.543$ vs.\ $0.514$). Optional \texttt{--privatize} export reaches $0.539$ ($-0.0019$ vs.\ full dual).

\textbf{Single-cell decoder ablation.} Table~\ref{tab:decoder_ablation} compares four decoders on the same $1{,}657$ library-adapted means $\hat{\boldsymbol{\mu}}^\prime_q$ and observed cell counts on the B3 2,000-gene panel. The script is \mbox{\path{benchmarks/run_decoder_ablation.py}}. Naive additive shifting ($\operatorname{clip}(\mathbf{C}_{\mathrm{ctrl}} + \hat{\boldsymbol{\delta}}'_q, 0, M)$) violates mean conservation at zero ($0.406$ Pearson $\Delta$, $41$ Holm losses vs.\ \texttt{State}).

Tiling the library-adapted condition mean across cells with zero dispersion preserves the exact $0.546$ condition-mean correlation\footnote{Tiling raw unadapted $\hat{\boldsymbol{\mu}}_q$ without control library scaling $s_{\mathrm{lib}} \in [1.06, 1.16]$ lowers evaluated Pearson $\Delta$ to $0.500$ ($1{,}563.9$ predicted DEs, $72/16/4$ Holm-92) solely from baseline library-depth mismatch against \texttt{adata\_real} controls.} and reaches $0.259$ \texttt{Overlap@N}, but its collapsed dispersion inflates predicted significant Wilcoxon DE genes $7.0\times$ ($1{,}425.4$ vs.\ $203.8$ real DEs), suffering $12$ Holm-significant DE precision losses. Safeguarded Newton--bisection with $\eta=0$ restores cell-to-cell variation ($130.0$ DEs, $82/1/9$ Holm), and Poisson-inspired detection scaling ($\eta=0.50$) lifts \texttt{Overlap@N} to $0.260$ and eliminates the final loss ($88/0/4$ Holm).

\begin{table}[!ht]
\centering
\footnotesize
\setlength{\tabcolsep}{3.4pt}
\caption{\textbf{Single-cell realization ablation across $1{,}657$ \texttt{B3} queries (\texttt{B3} 2,000-gene panel, \texttt{cell-eval v0.8.2}).} All four rows share identical library-adapted target means $\hat{\boldsymbol{\mu}}'_q$ (\texttt{benchmarks/decoder\_ablation\_results.json}); real cells average $203.8$ significant DEs ($\mathrm{FDR} < 0.05$).}
\label{tab:decoder_ablation}
\vspace{3pt}
\resizebox{\textwidth}{!}{%
\begin{tabular}{@{}lccccccc@{}}
\toprule
\textbf{Single-Cell Rule} & \textbf{Pearson $\Delta \uparrow$} & \textbf{DE Spear.\ $\uparrow$} & \textbf{Dir.\ $\uparrow$} & \textbf{Ov@$N \uparrow$} & \textbf{DE Rec.\ $\uparrow$} & \textbf{Pred.\ DEs} & \textbf{W/L/I (Holm-92)} \\
\midrule
Naive additive shift + clip & 0.406 & 0.539 & 0.817 & 0.152 & 0.496 & 970.9 & 31/44/17 (23/41/28) \\
Zero-disp.\ clone ($s_{\mathrm{lib}}$-adapted) & \textbf{0.546} & \textbf{0.724} & \textbf{0.915} & 0.259 & \textbf{0.710} & 1425.4 & 80/12/0 (80/12/0) \\
Newton ($\eta = 0.00$, no det.\ scale) & \textbf{0.546} & \textbf{0.724} & \textbf{0.915} & 0.248 & 0.334 & 130.0 & 86/1/5 (82/1/9) \\
\textbf{Poisson Newton ($\eta = 0.50$, Ours)} & \textbf{0.546} & \textbf{0.724} & \textbf{0.915} & \textbf{0.260} & 0.345 & \textbf{142.4} & \textbf{90/0/2 (88/0/4)} \\
\bottomrule
\end{tabular}%
}
\end{table}

\subsection{Unseen Single-Gene Perturbations (\texttt{Systema} and 4-Line Pure Unseen)}
\label{sec:systema}

\begin{figure}[!t]
  \centering
  \includegraphics[width=\textwidth]{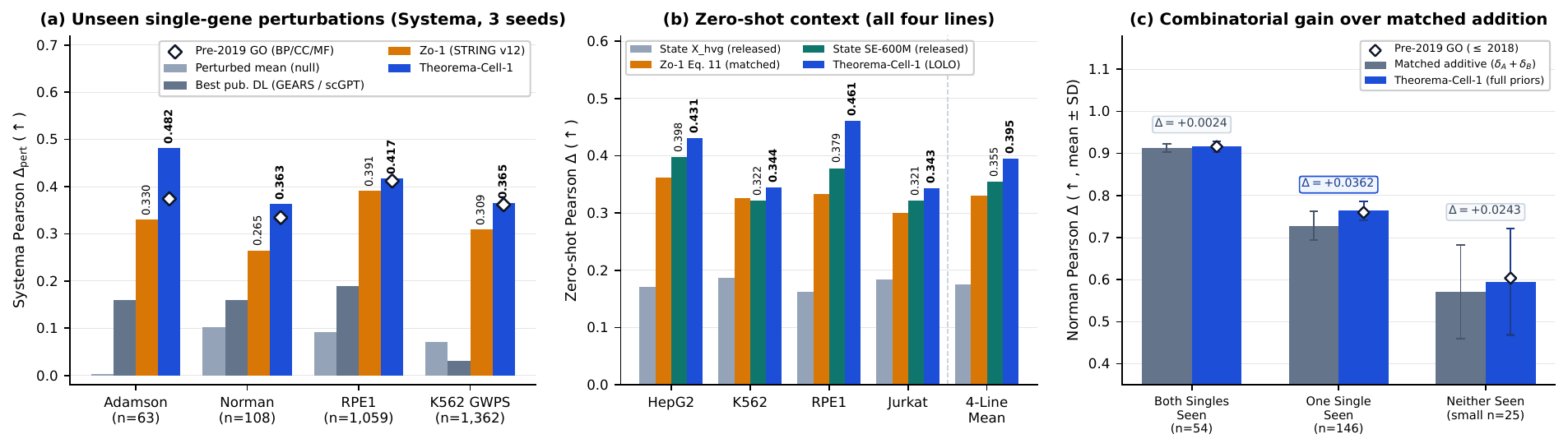}
  \caption{\textbf{Unseen single-gene targets (\texttt{Systema}), zero-shot cell lines, and combinatorial gains over matched addition.} \textbf{(a)} Mean Pearson $\Delta_{\mathrm{pert}}$ across three \texttt{GEARS} seeds on four \texttt{Systema} screens; white diamonds mark the $\le \text{2018-12-31}$ GO cutoff, ahead of published \texttt{Zo-1} on all four screens. \textbf{(b)} Zero-shot transfer across four Replogle cell lines ($5{,}486$ matched gene--line pairs) from target controls alone vs.\ released \texttt{State SE-600M} and \texttt{X\_hvg} scores and matched \texttt{Zo-1} Eq.~11. \textbf{(c)} \texttt{Norman} two-gene CRISPRa accuracy (mean $\pm$ SD across 3 seeds, \texttt{train}+\texttt{val}) comparing Theorema-Cell-1 against matched single-gene addition ($\boldsymbol{\delta}_A + \boldsymbol{\delta}_B$); callouts mark mean gain $\Delta$, concentrated when one partner is unseen ($+0.0362$, $n=146$), with wide seed variance on \emph{Neither Seen} ($n=25$).}
  \label{fig:systema}
\end{figure}

Table~\ref{tab:systema} and Figure~\ref{fig:systema}a evaluate unseen single-gene perturbations across the four \texttt{Systema} screens \citep{vinastorne2025systema}, pooling perturbation--seed observations across \texttt{GEARS} \texttt{simulation} seeds 1--3 for correlations and averaging predictions by unique gene for \texttt{CentroidAcc}.

\texttt{Adamson} and \texttt{Norman} use the standard upstream \texttt{GEARS} \texttt{.h5ad} files (matching \texttt{Zo-1}'s Table~11 null baseline to three decimals across all four correlation metrics),\footnote{Removing the upstream \texttt{Adamson} control-pool cells carrying \texttt{ASCC3}/\texttt{DNAJC19} guides changes seed-3 $\Delta_{\mathrm{pert}}$ by $< 2 \times 10^{-5}$; additionally, no \texttt{Adamson}-citing GO annotation survives fold-local IDF filtering.} while \texttt{Replogle RPE1} and \texttt{K562 GWPS} use official Figshare bulk tables with control-only $5{,}000$ Seurat-v1 HVGs ($3/4$ screens share K562 across \texttt{CRISPRi}/\texttt{CRISPRa}; because perturbed-mean null baselines differ slightly from \texttt{Zo-1}'s Table~11 on \texttt{RPE1} and \texttt{K562 GWPS}, external \texttt{Zo-1} rows on those two screens serve as published reference points).

\begin{table}[!ht]
\centering
\footnotesize
\setlength{\tabcolsep}{3.6pt}
\caption{\textbf{Unseen single-gene perturbation prediction and validity controls on \texttt{Systema} (\texttt{GEARS} \texttt{simulation} seeds 1--3; $n_{\mathrm{obs}}$ pooled gene--seed test pairs).} External \texttt{GEARS}/\texttt{scGPT} and \texttt{Zo-1} rows are published references; \texttt{CentroidAcc} on \texttt{Norman} reports exact single-gene pool ($0.558$; null $0.480$) and, in brackets, the all-condition pool including combinations (\textbf{0.682} vs.\ \texttt{Zo-1} $0.673$; null $0.601$).}
\label{tab:systema}
\vspace{3pt}
\resizebox{\textwidth}{!}{%
\begin{tabular}{@{}llccccc@{}}
\toprule
\textbf{Screen ($n_{\mathrm{obs}}$)} & \textbf{Method / Validity Control} & \textbf{Pearson $\Delta$} & \textbf{$\Delta_{20}$} & \textbf{Pearson $\Delta_{\mathrm{pert}} \uparrow$} & \textbf{$\Delta_{20,\mathrm{pert}} \uparrow$} & \textbf{CentroidAcc $\uparrow$} \\
\midrule
\multirow{6}{*}{\shortstack[l]{\textbf{Adamson}\\(\texttt{CRISPRi}, $63$)}}
  & Perturbed mean (matched null) & 0.704 & 0.730 & 0.003 & 0.087 & 0.450 \\
  & \texttt{GEARS} / \texttt{scGPT} (best pub.\ ref.) & 0.700 & 0.790 & 0.160 & 0.510 & 0.600 \\
  & \texttt{Zo-1} (pub.\ ref.) & 0.734 & 0.810 & 0.330 & 0.529 & 0.598 \\
  & Control: No self-target clamping & 0.761 & 0.793 & 0.428 & 0.359 & 0.581 \\
  & Control: Pre-2019 GO ($\le 2018$) & 0.745 & 0.825 & 0.374 & 0.601 & 0.601 \\
  & \textbf{Theorema-Cell-1} (dual / \texttt{--privatize}) & \textbf{0.770} & \textbf{0.853} & \textbf{0.482} & \textbf{0.639} & \textbf{0.624} \\
\midrule
\multirow{6}{*}{\shortstack[l]{\textbf{Norman}\\(\texttt{CRISPRa}, $108$)}}
  & Perturbed mean (matched null) & 0.486 & 0.520 & 0.102 & $-0.168$ & 0.480 [0.601] \\
  & \texttt{GEARS} / \texttt{scGPT} (best pub.\ ref.) & 0.490 & 0.590 & 0.160 & --- & [0.630] \\
  & \texttt{Zo-1} (pub.\ ref.) & 0.517 & 0.579 & 0.265 & 0.194 & [0.673] \\
  & Control: No self-target clamping & 0.544 & 0.590 & 0.329 & 0.239 & 0.542 [0.669] \\
  & Control: Pre-2019 GO ($\le 2018$) & 0.562 & \textbf{0.666} & 0.334 & 0.299 & 0.547 [0.669] \\
  & \textbf{Theorema-Cell-1} (dual / \texttt{--privatize}) & \textbf{0.564} & 0.658 & \textbf{0.363} & \textbf{0.351} & \textbf{0.558} [\textbf{0.682}] \\
\midrule
\multirow{7}{*}{\shortstack[l]{\textbf{Replogle RPE1}\\(\texttt{CRISPRi}, $1{,}059$)}}
  & Perturbed mean (matched null) & 0.548 & 0.599 & 0.091 & $-0.323$ & 0.503 \\
  & \texttt{GEARS} / \texttt{scGPT} (best pub.\ ref.) & 0.520 & 0.660 & 0.190 & --- & 0.590 \\
  & \texttt{Zo-1} (pub.\ ref.) & 0.599 & 0.752 & 0.391 & 0.474 & 0.696 \\
  & Control: No self-target clamping & 0.606 & 0.707 & 0.409 & 0.431 & 0.705 \\
  & Control: Pre-2019 GO ($\le 2018$) & 0.615 & 0.754 & 0.412 & 0.547 & 0.709 \\
  & \textbf{Theorema-Cell-1} (\texttt{--privatize} primal) & \textbf{0.617} & 0.750 & \textbf{0.425} & 0.548 & 0.709 \\
  & \textbf{Theorema-Cell-1} (shipped dual) & 0.615 & \textbf{0.755} & 0.417 & \textbf{0.554} & \textbf{0.713} \\
\midrule
\multirow{7}{*}{\shortstack[l]{\textbf{Replogle K562}\\(\texttt{GWPS}, $1{,}362$)}}
  & Perturbed mean (matched null) & 0.297 & 0.485 & 0.071 & $-0.187$ & 0.502 \\
  & \texttt{GEARS} / \texttt{scGPT} (best pub.\ ref.) & 0.290 & 0.460 & 0.030 & --- & 0.530 \\
  & \texttt{Zo-1} (pub.\ ref.) & 0.423 & 0.615 & 0.309 & 0.506 & 0.684 \\
  & Control: No self-target clamping & 0.428 & 0.615 & 0.344 & 0.422 & 0.682 \\
  & Control: Pre-2019 GO ($\le 2018$) & 0.442 & \textbf{0.708} & 0.362 & 0.583 & 0.692 \\
  & \textbf{Theorema-Cell-1} (\texttt{--privatize} primal) & \textbf{0.452} & 0.706 & \textbf{0.376} & 0.583 & 0.690 \\
  & \textbf{Theorema-Cell-1} (shipped dual) & 0.444 & \textbf{0.708} & 0.365 & \textbf{0.589} & \textbf{0.695} \\
\bottomrule
\end{tabular}%
}
\end{table}

Unified 7-channel Bio+RWR KRR with \emph{cis}-censored \emph{trans} fitting and \texttt{OOF} norm calibration exceeds published \texttt{Zo-1} on every metric across all four screens ($0.482$ vs.\ $0.330$, $0.363$ vs.\ $0.265$, $0.417$ vs.\ $0.391$, and $0.365$ vs.\ $0.309$ $\Delta_{\mathrm{pert}}$). Even without self-target clamping, pure \emph{trans} pathway propagation ($0.428 / 0.329 / 0.409 / 0.344$ $\Delta_{\mathrm{pert}}$) already exceeds \texttt{Zo-1} on all four screens; rank-128 \texttt{--privatize} spectral denoising lifts genome-wide \texttt{RPE1} and \texttt{K562 GWPS} further to $0.425$ and $0.376$. Under the $\le \text{2018-12-31}$ GO cutoff, $\Delta_{\mathrm{pert}}$ remains ahead of unrestricted published \texttt{Zo-1} on all four screens ($0.374, 0.334, 0.412, 0.362$), while \texttt{CentroidAcc} leads on the three single-gene screens and scored $0.669$ versus $0.673$ on \texttt{Norman}'s all-condition pool.

\textbf{Illustrative pathway biology and co-complex \emph{cis}-censoring.} Inspecting the highest-scoring withheld seed-1 \texttt{Adamson} knockdowns illustrates that multi-hop propagation reconstructs unfolded-protein-response (UPR) and secretory signatures for \texttt{EIF2B2} ($\Delta_{\mathrm{pert}}=0.864, r_\Delta=0.919$), \texttt{CARS} ($0.857$), ufmylation cofactor \texttt{DDRGK1} ($0.819, r_\Delta=0.973$), and ER--Golgi receptors \texttt{TMED2} ($0.670$) and \texttt{TMED10} ($0.625$). Across all $11$ withheld seed-1 \texttt{Adamson} target--readout pairs sharing protein-complex annotations, censoring on-target \emph{cis} guide entries during fitting reduces spurious self-knockdown effects in co-complex predictions, cutting co-complex readout MAE from $0.172 \to 0.047$: for example, on withheld ER-translocon \texttt{SEC61A1} knockdown, predicted \texttt{SEC61B} flips from $-0.263$ (uncensored) to $+0.110$ (observed $+0.181$), and on OST subunit \texttt{DAD1} knockdown, predicted \texttt{DDOST} shifts from $-0.017$ (uncensored) to $+0.218$ (observed $+0.242$).

To evaluate the same unseen-gene operator on the four Replogle--Nadig cell lines studied by \texttt{CellGemma-E4B} \citep{cellgemma2026} (with zero donor lines), Table~\ref{tab:pure_unseen_4line} reports within-line unseen-gene prediction on the \texttt{B3} 2,000-gene panel with norm calibration disabled ($\kappa = 1$, primal export) alongside \texttt{CellGemma-E4B}'s published micro-pseudobulk reference scores ($+0.105$ lift over matched Mean Shift, $+0.104$ pre-2019 GO; vs.\ $+0.103$ published lift under \texttt{CellGemma-E4B}'s protocol).

\begin{table}[!ht]
\centering
\footnotesize
\setlength{\tabcolsep}{4.0pt}
\caption{\textbf{4-Line Replogle--Nadig within-line unseen-gene prediction (\texttt{B3} 2,000-gene panel, $0$ donor lines, $\kappa = 1$, primal export, Pearson $\Delta \uparrow$).} \texttt{CellGemma-E4B} values are published micro-pseudobulk protein-coding references.}
\label{tab:pure_unseen_4line}
\vspace{3pt}
\resizebox{\textwidth}{!}{%
\begin{tabular}{@{}lccccc@{}}
\toprule
\textbf{Model / Protocol ($0$ Donor Lines)} & \textbf{HepG2 ($380$)} & \textbf{K562 ($407$)} & \textbf{RPE1 ($421$)} & \textbf{Jurkat ($449$)} & \textbf{Mean (Lift)} \\
\midrule
Mean Shift (matched local, \texttt{B3} 2,000-gene panel) & 0.413 & 0.280 & 0.523 & 0.318 & 0.383 (---) \\
Theorema-Cell-1 (Pre-2019 GO $\le 2018$, $\kappa = 1$) & \textbf{0.490} & 0.439 & \textbf{0.590} & 0.431 & 0.487 ($+0.104$) \\
\textbf{Theorema-Cell-1} (Full 7-ch priors, $\kappa = 1$, primal) & \textbf{0.490} & \textbf{0.442} & \textbf{0.590} & \textbf{0.434} & \textbf{0.489 ($+$0.105)} \\
\midrule
\texttt{CellGemma-E4B} (pub.\ ref.\ / study MS) & 0.57 / 0.44 & 0.45 / 0.34 & 0.61 / 0.54 & 0.45 / 0.35 & 0.520 / 0.418 ($+0.103$) \\
\bottomrule
\end{tabular}%
}
\end{table}

\subsection{Combinatorial CRISPRa Generalization (\texttt{Norman 2019})}
\label{sec:combo_results}

Table~\ref{tab:norman_combo} and Figure~\ref{fig:systema}c evaluate two-gene CRISPRa prediction ($1.16\,\mathrm{s}$ CPU fit/seed on Apple M4 Pro; mean $\pm$ sample SD across \texttt{GEARS} seeds 1--3) against matched local single-gene addition ($\boldsymbol{\delta}_A + \boldsymbol{\delta}_B$, substituting $\bar{\boldsymbol{\delta}}_{\mathrm{single}}$ for unseen partners) and Mean Shift, alongside published \texttt{CellGemma-E4B} micro-pseudobulk reference values.

\begin{table}[!ht]
\centering
\footnotesize
\setlength{\tabcolsep}{3.2pt}
\caption{\textbf{Combinatorial CRISPRa generalization on \texttt{Norman 2019} (\texttt{GEARS} \texttt{simulation}, mean $\pm$ SD across 3 seeds, Pearson $\Delta \uparrow$; $n_{\mathrm{obs}}$ pooled pair--seed test observations).} \texttt{Additive} and \texttt{Mean Shift} in main columns match \texttt{train}+\texttt{val}; \texttt{CellGemma-E4B} is a published micro-pseudobulk reference.}
\label{tab:norman_combo}
\vspace{3pt}
\resizebox{\textwidth}{!}{%
\begin{tabular}{@{}lcccccc@{}}
\toprule
\textbf{Split ($n_{\mathrm{obs}}$)} & \textbf{Ours (tr+val)} & \textbf{Pre-2019 GO} & \textbf{Add.\ (tr+val)} & \textbf{Mean Shift} & \textbf{Ours (train$^\dagger$)} & \textbf{CellGemma (pub./MS)} \\
\midrule
Both Singles Seen ($54$) & \textbf{0.916 $\pm$ 0.013} & \textbf{0.916 $\pm$ 0.013} & 0.914 $\pm$ 0.010 & 0.558 & 0.869 $\pm$ 0.042 & 0.74 $\pm$ 0.02 / 0.53 \\
One Single Seen ($146$) & \textbf{0.764 $\pm$ 0.023} & 0.760 $\pm$ 0.022 & 0.728 $\pm$ 0.034 & 0.562 & 0.751 $\pm$ 0.012 & 0.49 $\pm$ 0.02 / 0.46 \\
Neither Seen ($25$) & 0.595 $\pm$ 0.126 & \textbf{0.604 $\pm$ 0.102} & 0.571 $\pm$ 0.111 & 0.563 & 0.575 $\pm$ 0.173 & 0.55 $\pm$ 0.03 / 0.48 \\
\bottomrule
\multicolumn{7}{@{}l}{\scriptsize $^\dagger$Withholds \texttt{val} singles/pairs during fitting ($15/54$ and $14/146$ partners unseen); matched \texttt{train}-only additive scores $0.867 \pm 0.047$,}\\
\multicolumn{7}{@{}l}{\scriptsize $0.719 \pm 0.027$ ($+0.032$ lift), and $0.573 \pm 0.107$.}
\end{tabular}%
}
\end{table}

The largest aggregate advantage over single-gene addition occurs on \emph{One Single Seen} ($+0.0362$: $0.764$ vs.\ $0.728$; $+0.032$ under \texttt{train}-only: $0.751$ vs.\ $0.719$), illustrated by top seed-1 unseen-partner gains on \texttt{CBL + UBASH3A} (unseen \texttt{CBL}: $r = 0.812$ vs.\ $0.682$ additive), \texttt{CEBPB + PTPN12} (unseen \texttt{CEBPB}: $0.728$ vs.\ $0.591$), and \texttt{MAP2K6 + SPI1} (unseen \texttt{SPI1}: $0.582$ vs.\ $0.387$). When \emph{Both Singles} are measured, simple addition already nearly matches the full model ($0.914 \pm 0.010$ vs.\ $0.558$ Mean Shift, compared with $0.916 \pm 0.013$ for Theorema-Cell-1; $+0.0024$ aggregate gain). Among three of the largest seed-1 improvements over $\boldsymbol{\delta}_A + \boldsymbol{\delta}_B$, transcriptome RMSE fell by $32\%$ for \texttt{UBASH3B + PTPN12} ($0.0284 \to 0.0193$), $18\%$ for \texttt{FEV + ISL2} ($0.0425 \to 0.0349$), and $14\%$ for \texttt{FOXA1 + HOXB9} ($0.0333 \to 0.0287$), while Pearson $\Delta$ rose from $0.942$ to $0.976$, $0.920$ to $0.956$, and $0.929$ to $0.961$, respectively. \emph{Neither Single Seen} ($n_{\mathrm{obs}}=25$) reaches $0.595$ ($0.604$ pre-2019) vs.\ $0.571$ additive with wide seed variance.

\subsection{Zero-Shot Context Transfer from Target Controls Alone}
\label{sec:zeroshot}

Table~\ref{tab:zeroshot} and Figure~\ref{fig:systema}b evaluate Regime~IV on the preprint \texttt{X\_hvg} 2,000-gene panel when zero perturbations from the target cell line are available. We restricted evaluation to $5{,}486$ gene--line pairs with at least one measured donor response in another cell line; for each \texttt{State} model, we averaged the released per-perturbation Pearson $\Delta$ scores over the same matched targets within each cell line, then averaged across the four lines. Blending control-cosine donor weighting, cross-donor gene reliability, and donor-only \texttt{LODO} ridge reaches $0.395$ under nested $2 \to 1$ \texttt{LOLO-CV}, outperforming \texttt{State SE-600M} ($0.355$, released scores on matched targets) and matched local \texttt{Zo-1} Eq.~11 ($0.330$) across \emph{all four held-out cell lines}. A fixed 50/50 blend scores $0.397$ (differing only on Jurkat: $0.351$ vs.\ $0.343$), indicating that the transfer gain comes primarily from combining basal weighting with donor-only \texttt{LODO} denoising rather than fold-specific blend tuning.

\begin{table}[!ht]
\centering
\footnotesize
\setlength{\tabcolsep}{4.0pt}
\caption{\textbf{Zero-shot context transfer across four unscreened Replogle cell lines (preprint \texttt{X\_hvg} 2,000-gene panel, $5{,}486$ matched pairs, Pearson $\Delta \uparrow$, target controls only).} \texttt{State} rows aggregate released per-perturbation scores over identical targets; \texttt{Zo-1} Eq.~11 is matched local.}
\label{tab:zeroshot}
\vspace{3pt}
\resizebox{\textwidth}{!}{%
\begin{tabular}{@{}lccccc@{}}
\toprule
\textbf{Zero-Shot Method (Tier)} & \textbf{HepG2 ($1{,}278$)} & \textbf{K562 ($1{,}309$)} & \textbf{RPE1 ($1{,}433$)} & \textbf{Jurkat ($1{,}466$)} & \textbf{Mean} \\
\midrule
\texttt{State} zero-shot \texttt{X\_hvg} (released scores, matched targets) & 0.170 & 0.187 & 0.163 & 0.184 & 0.176 \\
\texttt{Zo-1} Eq.~11 undamped ratio, $\gamma = 1.0$ (matched local) & 0.362 & 0.326 & 0.333 & 0.301 & 0.330 \\
\texttt{State} zero-shot \texttt{SE-600M}, 167M cells (released scores, matched) & 0.398 & 0.322 & 0.379 & 0.321 & 0.355 \\
\textbf{Theorema-Cell-1} (Primary: Nested \texttt{LOLO-CV} Blend) & \textbf{0.431} & \textbf{0.344} & \textbf{0.461} & \textbf{0.343} & \textbf{0.395} \\
Theorema-Cell-1 (Sensitivity: Fixed 50/50 Blend) & 0.431 & 0.344 & 0.461 & 0.351 & 0.397 \\
\bottomrule
\end{tabular}%
}
\end{table}

\newpage
\subsection{Selective Prediction Calibration, Optional Primal Export, and Footprint}
\label{sec:reliability}

\begin{figure}[!t]
  \centering
  \includegraphics[width=\textwidth]{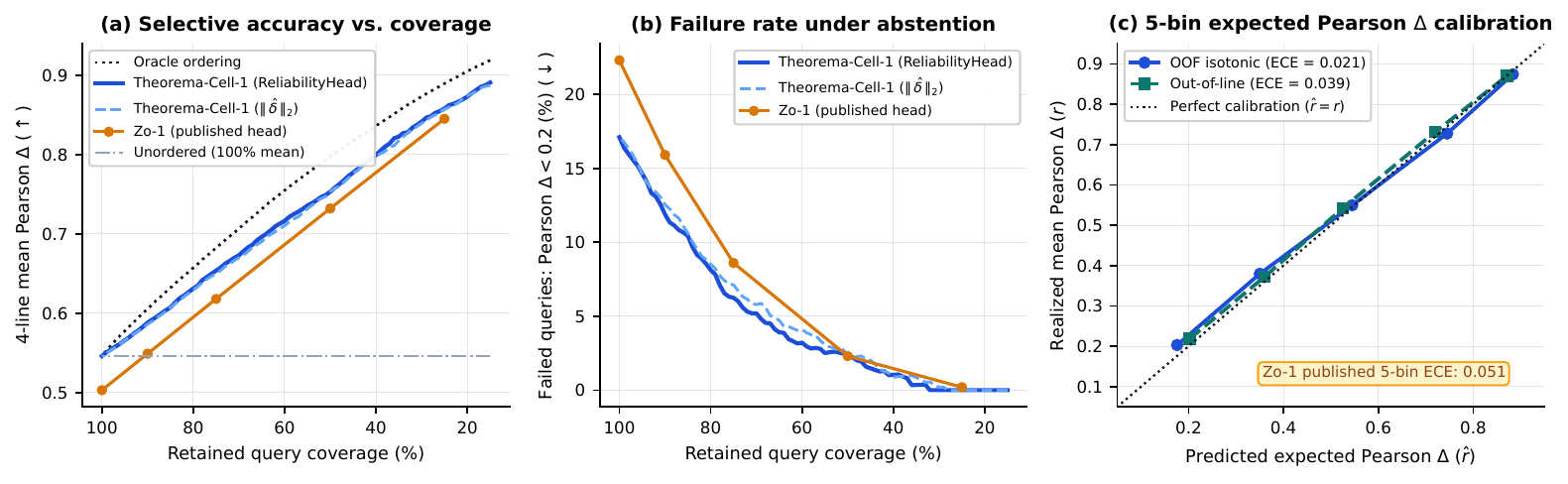}
  \caption{\textbf{Selective abstention and expected-correlation calibration across $1{,}657$ \texttt{B3} queries.} \textbf{(a)} 4-line mean Pearson $\Delta$ vs.\ retained coverage. \textbf{(b)} Failed query rate ($r < 0.2$) under abstention ($0.0\%$ at 25\% coverage). \textbf{(c)} 5-quantile-bin calibration curve comparing predicted $\hat{r}_q$ against realized Pearson $\Delta$ for strictly nested in-line \texttt{OOF} ($\mathrm{ECE}=0.021$) and train-only out-of-line calibration ($\mathrm{ECE}=0.039$).}
  \label{fig:reliability}
\end{figure}

\textbf{Selective prediction.} Table~\ref{tab:selective} and Figure~\ref{fig:reliability} evaluate \texttt{ReliabilityHead} on \texttt{B3}, ranking queries within each cell line and averaging across lines. Ranking predictions by expected reliability increases mean Pearson $\Delta$ from $0.546$ at full coverage ($17.1\%$ failures below $0.2$) to $0.753$ at $50\%$ coverage ($2.4\%$ failures) and $0.858$ at $25\%$ coverage. Among the $414$ highest-ranked queries ($162$ distinct genes), no prediction falls below Pearson $\Delta = 0.2$, and per-query win rates against rescored \texttt{State} rise from $83.6\%$ (Q1) and $94.2\%$ (Q2) to ${\sim}97\%$ in Q3--Q4 ($97.3\%$, $97.0\%$).

\textbf{Comparison with shift-norm ranking.} Predicted shift magnitude $\|\hat{\boldsymbol{\delta}}_q\|_2$ provides a strong alternative ranking, reaching $0.754$ at $50\%$ coverage and $0.857$ with $0.0\%$ failures across its $414$ top-quarter queries ($169$ distinct genes). \texttt{ReliabilityHead} improves rank correlation ($\rho = 0.848$ vs.\ $0.835$) and failure discrimination (AUROC $0.877$ vs.\ $0.860$; $75\%$-coverage failures $6.2\%$ vs.\ $7.1\%$) while additionally providing calibrated estimates of expected Pearson $\Delta$.

\textbf{Expected-correlation calibration and illustrative queries.} Across 5 quantile bins under the benchmark ranking order, expected calibration error (ECE) is $0.021$ in-line \texttt{OOF} and $0.039$ under train-only out-of-line calibration (vs.\ published \texttt{Zo-1} $0.051$); a 20-bin sensitivity check under the same ordering yields $0.038$ in-line and $0.050$ out-of-line. Of the $442$ queries at or above their cell line's $25\%$ coverage cutoff, $361$ scored strictly above it and $81$ tied at it; all $442$ achieved Pearson $\Delta \ge 0.2$, so the zero-failure result holds for any choice among the tied queries. Inspecting the extreme top and bottom predicted-reliability queries illustrates that \texttt{ReliabilityHead} assigns top expected correlations ($\hat{r} \in [0.952, 0.973]$) to conserved essential complexes (\texttt{EIF2B5} on RPE1: $\hat{r}=0.964$, realized $r=0.982$; ribosomal \texttt{RPL23A} on HepG2: $\hat{r}=0.973, r=0.978$; spliceosomal \texttt{SF3B5}: $\hat{r}=0.952, r=0.928$; Integrator \texttt{INTS2}: $\hat{r}=0.952, r=0.937$) while scoring transcriptionally silent knockdowns near zero (\texttt{TMEM127} on Jurkat: $\hat{r}=-0.015, r=0.038$; \texttt{ARL4D} on HepG2: $\hat{r}=-0.004, r=0.199$).

\begin{table}[!ht]
\centering
\footnotesize
\setlength{\tabcolsep}{3.4pt}
\caption{\textbf{Selective prediction and 5-bin expected-correlation calibration across $1{,}657$ \texttt{B3} queries.} Queries are ranked within each line and averaged across the four lines; \texttt{Zo-1} is a published reference.}
\label{tab:selective}
\vspace{3pt}
\resizebox{\textwidth}{!}{%
\begin{tabular}{@{}lccccccccc@{}}
\toprule
& & & \multicolumn{2}{c}{\textbf{5-Bin ECE $\downarrow$}} & \multicolumn{4}{c}{\textbf{Mean Pearson $\Delta \uparrow$ (Failed $<0.2$ $\downarrow$)}} \\
\cmidrule(lr){4-5}\cmidrule(lr){6-9}
\textbf{Confidence Head} & \textbf{Spear.\ $\rho$} & \textbf{AUROC} & \textbf{In} & \textbf{Out} & \textbf{100\%} & \textbf{75\%} & \textbf{50\%} & \textbf{25\%} \\
\midrule
\texttt{Zo-1} (pub.\ ref.) & \textbf{0.867} & \textbf{0.899} & --- & 0.051 & 0.503 (22.3\%) & 0.618 (8.6\%) & 0.732 (\textbf{2.3\%}) & 0.845 (0.2\%) \\
Shift norm ($\|\hat{\boldsymbol{\delta}}_q\|_2$) & 0.835 & 0.860 & --- & --- & \textbf{0.546} (\textbf{17.1\%}) & 0.650 (7.1\%) & \textbf{0.754} (2.4\%) & 0.857 (\textbf{0.0\%}) \\
\textbf{\texttt{ReliabilityHead}} & 0.848 & 0.877 & \textbf{0.021} & \textbf{0.039} & \textbf{0.546} (\textbf{17.1\%}) & \textbf{0.654} (\textbf{6.2\%}) & 0.753 (2.4\%) & \textbf{0.858} (\textbf{0.0\%}) \\
\bottomrule
\end{tabular}%
}
\end{table}

The eight dual checkpoints ($249.7$ MiB for \texttt{B3}, $64.0$ MiB for seed-1 \texttt{Systema}) and prior pack ($51.7$ MiB) total $365.4$ MiB including JSON configs. The \texttt{--privatize} exports omit training-row tensors and target-gene lists (Table~\ref{tab:privatize_audit}). Fits take $5.3$--$6.1$ s per \texttt{B3} line ($254.7$ MiB total) and $0.17$--$11.2$ s per \texttt{Systema} screen ($70.9$ MiB total).

\section{Discussion and Limitations}

Across partially screened cross-context transport, unseen single-gene screens, two-gene CRISPRa combinations, and zero-shot transfer into unscreened cell lines, compact closed-form and spectral operators grounded in measured perturbation screens and curated molecular graphs match or outperform models pretrained on tens to hundreds of millions of profiles while fitting in seconds on a CPU. Because these benchmarks vary model architecture, training corpora, and biological priors simultaneously, our results do not isolate the marginal effect of adding pretraining to an identical operator; rather, they establish that large-scale observational pretraining is not required to achieve competitive transfer, unseen-target propagation, or single-cell differential-expression recovery.

Four limitations bound our claims: (1)~\textbf{Genetic-only scope:} Small-molecule compound--dose screens (e.g., \texttt{Tahoe-100M}) are outside this release. (2)~\textbf{DE Recall \& external protocols:} Our unshrunk control pool trails published \texttt{Zo-1} DE Recall by $0.009$ ($0.345$ vs.\ $0.354$), and comparisons against published \texttt{Zo-1}, \texttt{X-Cell 55M}, and \texttt{CellGemma-E4B} reflect literature reference points rather than shared-preprocessing reruns. (3)~\textbf{Two-gene additive baseline:} When both single-gene responses are measured, global condition-mean correlation is already dominated by $\boldsymbol{\delta}_A + \boldsymbol{\delta}_B$ ($0.914$ vs.\ $0.916$), while \texttt{combo\_seen0} ($n_{\mathrm{obs}}=25$) has high seed variance. (4)~\textbf{Marginal vs.\ joint cell distributions:} Our coordinatewise iterative decoder targets marginal DE and condition-mean conservation rather than gene--gene covariance shifts, bimodal subpopulations, or per-cell UMI simplex coupling, regimes where calibrated metrics highlight complementary strengths of deep generative models \citep{miller2026calibrated}.

Taken together, the value of additional modeling complexity depends on which experimental measurements are missing. When both constituent single-gene responses are available, simple addition is already highly effective. When a target gene or entire cellular context is unmeasured, curated biological annotations and cross-context perturbation measurements become particularly valuable. These findings support treating the structure of available experimental information as a central design consideration for virtual-cell models.

\section*{Reproducibility, Code, and Weights Availability}

{\raggedright All source code, SHA-256-pinned prior builders (\path{scripts/build_priors.py}), benchmark downloaders (\path{scripts/download_benchmark_data.py}), split manifests (\path{splits/}), evaluation scripts (\path{benchmarks/run_b3.py}, \path{benchmarks/run_decoder_ablation.py}, \path{benchmarks/run_systema.py}, \path{benchmarks/audit_receipt.py} \texttt{--verify}), and machine-readable result JSONs are released on GitHub (\url{https://github.com/TheoremaAI/theorema-cell-1}), while the eight pre-fitted dual \texttt{safetensors} model checkpoints and 7-channel prior pack are distributed on Hugging Face (\url{https://huggingface.co/TheoremaAI/theorema-cell-1}), all under \textbf{CC BY-NC-SA 4.0} for non-commercial research (\textbf{CC BY 4.0}/\textbf{CC0} upstream priors; commercial licensing available via Theorema AI). Artifact hashes are verified via \path{benchmarks/AUDIT_RECEIPT.json}; cold-start refits across OS/BLAS backends produce deterministic \path{config.json} manifests and reproduce metrics within $<10^{-8}$ (\texttt{Systema}) and $\pm 0.001$ (\texttt{B3} 4-line means).\par}

{\small
\setlength{\bibsep}{2.5pt}
\bibliographystyle{unsrtnat}
\bibliography{references}

\begin{thebibliography}{25}
\providecommand{\natexlab}[1]{#1}
\providecommand{\url}[1]{\texttt{#1}}
\expandafter\ifx\csname urlstyle\endcsname\relax
  \providecommand{\doi}[1]{doi: #1}\else
  \providecommand{\doi}{doi: \begingroup \urlstyle{rm}\Url}\fi

\bibitem[Bunne et~al.(2024)Bunne, Roohani, Rosen, Gupta, Zhang, Roed,
  Alexandrov, AlQuraishi, Brennan, Burkhardt, et~al.]{bunne2024virtual}
Charlotte Bunne, Yusuf Roohani, Yanay Rosen, Ankit Gupta, Xikun Zhang, Marcel
  Roed, Theo Alexandrov, Mohammed AlQuraishi, Patricia Brennan, Daniel~B.
  Burkhardt, et~al.
\newblock How to build the virtual cell with artificial intelligence:
  Priorities and opportunities.
\newblock \emph{Cell}, 187\penalty0 (25):\penalty0 7045--7063, 2024.

\bibitem[Replogle et~al.(2022)Replogle, Saunders, Pogson, Hussmann, Lenail,
  Guna, Mascibroda, Wagner, Adelman, Lithwick-Yanai,
  et~al.]{replogle2022mapping}
Joseph~M. Replogle, Reuben~A. Saunders, Angela~N. Pogson, Jeffrey~A. Hussmann,
  Alexander Lenail, Alina Guna, Lauren Mascibroda, Eric~J. Wagner, Karen
  Adelman, Gila Lithwick-Yanai, et~al.
\newblock Mapping information-rich genotype-phenotype landscapes with
  genome-scale {Perturb-seq}.
\newblock \emph{Cell}, 185\penalty0 (14):\penalty0 2559--2575, 2022.

\bibitem[Theodoris et~al.(2023)Theodoris, Xiao, Chopra, Chaffin, Al~Sayed,
  Hill, Mantineo, Brydon, Zeng, Liu, and Ellinor]{theodoris2023geneformer}
Christina~V. Theodoris, Ling Xiao, Anant Chopra, Mark~D. Chaffin, Zeina~R.
  Al~Sayed, Matthew~C. Hill, Helene Mantineo, Elizabeth~M. Brydon, Zexian Zeng,
  X.~Shirley Liu, and Patrick~T. Ellinor.
\newblock Transfer learning enables predictions in network biology.
\newblock \emph{Nature}, 618\penalty0 (7965):\penalty0 616--624, 2023.

\bibitem[Cui et~al.(2024)Cui, Wang, Maan, Pang, Luo, Duan, and
  Wang]{cui2024scgpt}
Haotian Cui, Chloe Wang, Hassaan Maan, Kuan Pang, Fengning Luo, Nan Duan, and
  Bo~Wang.
\newblock {scGPT}: toward building a foundation model for single-cell
  multi-omics using generative {AI}.
\newblock \emph{Nature Methods}, 21\penalty0 (8):\penalty0 1470--1480, 2024.

\bibitem[Hao et~al.(2024)Hao, Gong, Zeng, Liu, Guo, Cheng, Wang, Ma, Song, and
  Zhang]{hao2024scfoundation}
Minsheng Hao, Jing Gong, Xin Zeng, Chiming Liu, Yucheng Guo, Xingyi Cheng,
  Taifeng Wang, Jianzhu Ma, Le~Song, and Xuegong Zhang.
\newblock Large-scale foundation model on single-cell transcriptomics.
\newblock \emph{Nature Methods}, 21\penalty0 (8):\penalty0 1481--1491, 2024.

\bibitem[Adduri et~al.(2026)Adduri, Gautam, Bevilacqua, Naghipourfar, Imran,
  Shah, Teyssier, Verma, Carpenter, Eraslan, et~al.]{adduri2026state}
Abhinav~K. Adduri, Dhruv Gautam, Beatrice Bevilacqua, Mohsen Naghipourfar,
  Alishba Imran, Rohan Shah, Noam Teyssier, Rishi Verma, Christopher Carpenter,
  Basak Eraslan, et~al.
\newblock Predicting cellular responses to perturbation across diverse contexts
  with {State}.
\newblock \emph{Cell}, 189\penalty0 (19):\penalty0 5914--5931, 2026.

\bibitem[Wang et~al.(2026{\natexlab{a}})Wang, Karimzadeh, Ravindra, Bounds,
  Alerasool, Huang, et~al.]{wang2026xcell}
Chloe Wang, Mehran Karimzadeh, Neal~G. Ravindra, Lexi~R. Bounds, Nader
  Alerasool, Ann~C. Huang, et~al.
\newblock {X-Cell}: Scaling causal perturbation prediction across diverse
  cellular contexts via diffusion language models.
\newblock Technical report, Xaira Therapeutics, 2026{\natexlab{a}}.

\bibitem[Wang et~al.(2026{\natexlab{b}})Wang, Mahmoudieh, Zhou, Zhu, Alber,
  et~al.]{cellgemma2026}
Eric Wang, Parsa Mahmoudieh, Wei Zhou, Daniel Zhu, Samuel Alber, et~al.
\newblock Predicting transcriptional responses to diverse perturbations with
  {CellGemma}.
\newblock \emph{bioRxiv}, 2026{\natexlab{b}}.
\newblock Model release: \texttt{google/cellgemma-e4b} (Gemma 4 E4B
  architecture).

\bibitem[Ahlmann-Eltze et~al.(2025)Ahlmann-Eltze, Huber, and
  Anders]{ahlmann2025linear}
Constantin Ahlmann-Eltze, Wolfgang Huber, and Simon Anders.
\newblock Deep-learning-based gene perturbation effect prediction does not yet
  outperform simple linear baselines.
\newblock \emph{Nature Methods}, 22:\penalty0 1657--1661, 2025.

\bibitem[Roohani et~al.(2024)Roohani, Huang, and Leskovec]{roohani2024gears}
Yusuf Roohani, Kexin Huang, and Jure Leskovec.
\newblock Predicting transcriptional outcomes of novel multigene perturbations
  with {GEARS}.
\newblock \emph{Nature Biotechnology}, 42\penalty0 (6):\penalty0 927--935,
  2024.

\bibitem[Kedzierska et~al.(2025)Kedzierska, Crawford, Amini, and
  Lu]{kedzierska2025zero}
Kasia~Z. Kedzierska, Lorin Crawford, Ava~P. Amini, and Alex~X. Lu.
\newblock Zero-shot evaluation reveals limitations of single-cell foundation
  models.
\newblock \emph{Genome Biology}, 26:\penalty0 101, 2025.

\bibitem[Vi{\~n}as~Torn{\'e} et~al.(2026)Vi{\~n}as~Torn{\'e}, Wiatrak, Piran,
  Fan, Jiang, Teichmann, Nitzan, and Brbi{\'c}]{vinastorne2025systema}
Ramon Vi{\~n}as~Torn{\'e}, Maciej Wiatrak, Zoe Piran, Shuyang Fan, Liangze
  Jiang, Sarah~A. Teichmann, Mor Nitzan, and Maria Brbi{\'c}.
\newblock Systema: a framework for evaluating genetic perturbation response
  prediction beyond systematic variation.
\newblock \emph{Nature Biotechnology}, 44\penalty0 (6):\penalty0 1050--1059,
  2026.
\newblock Epub 2025; doi:10.1038/s41587-025-02777-8.

\bibitem[Brilli and Georgila(2026)]{brilli2026zo1}
Danai Brilli and Maria Georgila.
\newblock Retrieval, not pretraining: {Zo-1} sets the state of the art in
  single-cell perturbation prediction.
\newblock \emph{arXiv preprint arXiv:2612.04139}, 2026.

\bibitem[Page et~al.(1999)Page, Brin, Motwani, and Winograd]{page1999pagerank}
Lawrence Page, Sergey Brin, Rajeev Motwani, and Terry Winograd.
\newblock The {PageRank} citation ranking: Bringing order to the web.
\newblock Technical report, Stanford InfoLab, 1999.

\bibitem[Hofree et~al.(2013)Hofree, Shen, Carter, Gross, and
  Ideker]{hofree2013network}
Matan Hofree, John~P. Shen, Hannah Carter, Andrew Gross, and Trey Ideker.
\newblock Network-based stratification of tumor mutations.
\newblock \emph{Nature Methods}, 10\penalty0 (11):\penalty0 1108--1115, 2013.

\bibitem[Szklarczyk et~al.(2023)Szklarczyk, Kirsch, Koutrouli, Nastou,
  Mehryary, Hachilif, Gable, Fang, Doncheva, Pyysalo,
  et~al.]{szklarczyk2023string}
Damian Szklarczyk, Rebecca Kirsch, Mikaela Koutrouli, Katerina Nastou, Farrokh
  Mehryary, Radja Hachilif, Annika~L. Gable, Tao Fang, Nadezhda~T. Doncheva,
  Sampo Pyysalo, et~al.
\newblock The {STRING} database in 2023: protein--protein association networks
  and functional enrichment analyses for any sequenced genome of interest.
\newblock \emph{Nucleic Acids Research}, 51\penalty0 (D1):\penalty0 D638--D646,
  2023.

\bibitem[Holm(1979)]{holm1979simple}
Sture Holm.
\newblock A simple sequentially rejective multiple test procedure.
\newblock \emph{Scandinavian Journal of Statistics}, 6\penalty0 (2):\penalty0
  65--70, 1979.

\bibitem[Nadig et~al.(2025)Nadig, Replogle, Pogson, Murthy, McCarroll,
  Weissman, Robinson, and O'Connor]{nadig2025transcriptome}
Ajay Nadig, Joseph~M. Replogle, Angela~N. Pogson, Mukundh Murthy, Steven~A.
  McCarroll, Jonathan~S. Weissman, Elise~B. Robinson, and Luke~J. O'Connor.
\newblock Transcriptome-wide analysis of differential expression in
  perturbation atlases.
\newblock \emph{Nature Genetics}, 57\penalty0 (5):\penalty0 1228--1237, 2025.

\bibitem[Adamson et~al.(2016)Adamson, Norman, Jost, Cho, Nu{\~n}ez, Chen,
  Villalta, Gilbert, Horlbeck, Hein, et~al.]{adamson2016multiplexed}
Britt Adamson, Thomas~M. Norman, Marco Jost, Min~Y. Cho, James~K. Nu{\~n}ez,
  Yuwen Chen, Jacqueline~E. Villalta, Luke~A. Gilbert, Max~A. Horlbeck,
  Marco~Y. Hein, et~al.
\newblock A multiplexed single-cell {CRISPR} screening platform enables
  systematic dissection of the unfolded protein response.
\newblock \emph{Cell}, 167\penalty0 (7):\penalty0 1867--1882, 2016.

\bibitem[Norman et~al.(2019)Norman, Horlbeck, Replogle, Ge, Xu, Jost, Gilbert,
  and Weissman]{norman2019exploring}
Thomas~M. Norman, Max~A. Horlbeck, Joseph~M. Replogle, Alex~Y. Ge, Albert Xu,
  Marco Jost, Luke~A. Gilbert, and Jonathan~S. Weissman.
\newblock Exploring genetic interaction manifolds constructed from rich
  single-cell phenotypes.
\newblock \emph{Science}, 365\penalty0 (6455):\penalty0 786--793, 2019.

\bibitem[{The Gene Ontology Consortium}(2023)]{geneontology2023}
{The Gene Ontology Consortium}.
\newblock The {Gene Ontology} knowledgebase in 2023.
\newblock \emph{Genetics}, 224\penalty0 (1):\penalty0 iyad031, 2023.

\bibitem[Milacic et~al.(2024)Milacic, Beavers, Conley, Gong, Gillespie, Griss,
  Haw, Jassal, Matthews, May, et~al.]{milacic2024reactome}
Marija Milacic, Deidre Beavers, Patrick Conley, Chuqiao Gong, Marc Gillespie,
  Johannes Griss, Robin Haw, Bijay Jassal, Lisa Matthews, Bruce May, et~al.
\newblock The {Reactome} pathway knowledgebase 2024.
\newblock \emph{Nucleic Acids Research}, 52\penalty0 (D1):\penalty0 D672--D678,
  2024.

\bibitem[Kessy et~al.(2018)Kessy, Lewin, and Strimmer]{kessy2018optimal}
Agnan Kessy, Alex Lewin, and Korbinian Strimmer.
\newblock Optimal whitening and decorrelation.
\newblock \emph{The American Statistician}, 72\penalty0 (4):\penalty0 309--314,
  2018.

\bibitem[Sch{\"o}nemann(1966)]{schonemann1966generalized}
Peter~H. Sch{\"o}nemann.
\newblock A generalized solution of the orthogonal {Procrustes} problem.
\newblock \emph{Psychometrika}, 31\penalty0 (1):\penalty0 1--10, 1966.

\bibitem[Miller et~al.(2026)Miller, Mejia, Leblanc, Swain, Wang, and
  de~Lima~Camillo]{miller2026calibrated}
Henry~E. Miller, Gabriel~M. Mejia, Francis J.~A. Leblanc, Brendan Swain,
  Bo~Wang, and Lucas~Paulo de~Lima~Camillo.
\newblock Deep learning perturbation models can outperform baselines on
  calibrated metrics.
\newblock \emph{Nature Biotechnology}, 2026.
\newblock doi:10.1038/s41587-026-03307-w.

\end{thebibliography}
}

\newpage
\appendix
\section{Frozen Hyperparameters, Metric Suite, and Checkpoint Footprint}
\label{app:hyperparams}

Every result uses the frozen configuration (\texttt{ModelConfig} in \path{src/theorema_cell/operator.py}) in Table~\ref{tab:hyperparams}. Upstream prior archives are verified against exact SHA-256 digests in \path{scripts/build_priors.py}:
\begin{itemize}[leftmargin=1.5em,itemsep=0pt,topsep=0pt,parsep=0pt]
  \item \texttt{STRING v12.0} info (\path{9606.protein.info.v12.0.txt.gz}):\\ {\scriptsize\texttt{144de4b0d98c6a7dfde6ddc2591cf88657f27b989eadff4f501450c3ed1f0f1c}}
  \item \texttt{STRING v12.0} links (\path{9606.protein.links.detailed.v12.0.txt.gz}):\\ {\scriptsize\texttt{28a2ea3b22c964e691c0f2f934c5e3e397a4b0a12c833d8787fa02b7847b91b6}}
  \item \texttt{EBI GOA v249} (\path{goa_human.gaf.249.gz}):\\ {\scriptsize\texttt{10e4bbd1655098e01f471359fb10c1b82c9a66cf6afe3011e04d2373e72256cc}}
  \item \texttt{Reactome v98} (\path{UniProt2Reactome.txt}):\\ {\scriptsize\texttt{e16cf600292fc592957daf696ab5ffd9373ed6b49582def5988ec5bedfcc48cf}}
\end{itemize}
{\raggedright The $23$ \texttt{cell-eval v0.8.2} metrics per \texttt{B3} cell line are: \path{pearson_delta}, \path{de_spearman_lfc_sig}, \path{de_direction_match}, \path{de_sig_genes_recall}, \path{overlap_at_N}, \path{overlap_at_50}, \path{overlap_at_100}, \path{overlap_at_200}, \path{overlap_at_500}, \path{precision_at_N}, \path{precision_at_50}, \path{precision_at_100}, \path{precision_at_200}, \path{precision_at_500}, \path{roc_auc}, \path{pr_auc}, \path{discrimination_score_l1}, \path{discrimination_score_l2}, \path{discrimination_score_cosine}, \path{mae}, \path{mae_delta}, \path{mse}, and \path{mse_delta}.\par}

\begin{table}[!ht]
\centering
\footnotesize
\renewcommand{\arraystretch}{0.90}
\setlength{\tabcolsep}{3.6pt}
\caption{\textbf{Frozen hyperparameters of Theorema-Cell-1 across all four genetic perturbation regimes.}}
\label{tab:hyperparams}
\vspace{1pt}
\begin{tabular}{@{}L{0.18\textwidth}L{0.19\textwidth}L{0.58\textwidth}@{}}
\toprule
\textbf{Module} & \textbf{Component} & \textbf{Frozen Value} \\
\midrule
\multirow{3}{*}{7-Channel Priors}
  & \texttt{STRING v12.0} & \texttt{experimental}, \texttt{database} only (Noisy-OR $p_0=0.041$, $\ge 0.70$, top-$32$ + \texttt{RWR} $\alpha \in \{0.50, 0.75\}$, $T \in \{18, 24\}$, top-$128$) \\
  & Ontologies \& modules & \texttt{GO\_BP}, \texttt{GO\_CC}, \texttt{GO\_MF} (\texttt{GOA v249}), \texttt{Reactome v98}, \texttt{STRING} modules ($\ge 0.80$, degree $2..80$) \\
  & Fold-local TF-IDF & $2 \le \mathrm{df}(t) \le 0.95 N_{\mathrm{fit}}$, $\mathrm{idf}(t) = \sqrt{\ln(1 + N_{\mathrm{fit}}/\mathrm{df}(t))}$, double-centered, unit mean diagonal \\
\midrule
\multirow{3}{*}{Regime I: Transport}
  & Linear \& KRR/MLP & Pooled ridge ($\mu=0.1, \lambda=10, r=128$); slot ridge ($\mu_{\mathrm{slot}}=0.25, \lambda_{\mathrm{slot}}=25, r=128$); Linear ($\alpha\!\in\!\{1,3\}$), Cosine ($0.6\!+\!0.4$), RBF ($0.5\!+\!0.5$) + $0.14\,\mathbf{K}_{\mathrm{bio}}$; Bio KRR ($\alpha\!=\!3$); MLP $(30, 80, 200)$ \\
  & Retrieval \& stacking & Slot cosine kNN ($k=20, \tau=10$); ZCA Procrustes kNN ($r=64, k=20, \tau=10$, top-2 donor gate, $w_{\mathrm{inv}} \in \{0..0.20\}$); 5-fold \texttt{OOF} Pearson-simplex ($\lambda_w = 10^{-4}$) \\
\midrule
Regime II: Unseen
  & 7-ch Bio+\texttt{RWR} KRR & 5-fold \texttt{OOF} $\alpha_m \in \{0.3,1,3,10\}$, MSE-simplex $\mathbf{w}_{\mathrm{ch}}$ ($\lambda_w = \max(10^{-4}, 5/N)$, $0.15$ uniform floor), $\alpha^* \in \{0.3,0.7,1.5,3,6,12\}$, Pareto $\kappa \in [1,5]$ ($\bar{r}_\kappa \ge \bar{r}_1 - 0.006$) \\
\midrule
Regime III: Pairs
  & Epistasis + \texttt{OOF} rules & 6-term basis ($10^{-3}\mathbf{I}_6$) + rank-$\le 32$ SVD ridge ($\lambda_{\mathrm{epi}} \in \{1,5,20,100,500,10^6\}$); 5-term \texttt{OOF} \texttt{seen1}/\texttt{seen0} ($10^{-2}\mathbf{I}_5$) \\
\midrule
Regime IV: Zero-Shot
  & Cosine + Rel + \texttt{LODO} & Control-cosine ($\tau=0.08, \gamma=0.5$, ratio clip $[0.1,4]$) $\times$ donor reliability ($\beta=0.5$, floor $0.1$) + \texttt{LODO} ridge ($\gamma=0.75, \mu=10, \lambda=100$); nested \texttt{LOLO-CV} $w_{\mathrm{lodo}} \in \{0..1\}$ \\
\midrule
Decoder \& Calibration
  & Newton + \texttt{ReliabilityHead} & Library scale $s_{\mathrm{lib}}$, $\eta = 0.50$ (clip $[0,20]$), $g_s = 0.20$, $18$ steps, $M = \ln(10^4)$; strictly nested 5-fold outer-refit \texttt{OOF} Ridge ($\alpha = 10$) + Isotonic $[-0.2, 1.0]$ \\
\bottomrule
\end{tabular}
\end{table}

\begin{table}[!ht]
\centering
\footnotesize
\renewcommand{\arraystretch}{0.77}
\setlength{\tabcolsep}{3.4pt}
\caption{\textbf{Dual checkpoints and \texttt{--privatize} exports (Apple M4 Pro, two CPU threads).} Stored entries include features, responses and indices. Per-line times are rounded. The row/list audit covers primal exports. B3 times show fitting alone and, in parentheses, fitting with calibration. B3 scores use preprint \texttt{X\_hvg} pseudobulks (Table~\ref{tab:b3_parity}). \texttt{Systema} sizes and times use seed 1 and scores pool three seeds (Table~\ref{tab:systema}).}
\label{tab:privatize_audit}
\vspace{1pt}
\resizebox{\textwidth}{!}{%
\begin{tabular}{@{}llcccccc@{}}
\toprule
\textbf{Checkpoint} & \textbf{$N_{\mathrm{fit}} \times G$ (Stored Entries)} & \textbf{Dual} & \textbf{\texttt{--privatize}} & \textbf{CPU Fit Time} & \textbf{Priv.\ $0$-Row/List} & \textbf{Dual} & \textbf{Priv.} \\
\midrule
B3 HepG2 & $900 \times 2{,}000$ ($15.4\mathrm{M}$) & $58.9\,\mathrm{MiB}$ & $82.1\,\mathrm{MiB}$ & $7.7\,\mathrm{s}$ ($38.0\,\mathrm{s}$ cal.) & Yes / Yes & $0.543$ & $0.542$ \\
B3 K562 & $910 \times 2{,}000$ ($15.6\mathrm{M}$) & $59.4\,\mathrm{MiB}$ & $57.0\,\mathrm{MiB}$ & $7.9\,\mathrm{s}$ ($39.6\,\mathrm{s}$ cal.) & Yes / Yes & $0.493$ & $0.491$ \\
B3 RPE1 & $1{,}014 \times 2{,}000$ ($15.1\mathrm{M}$) & $57.5\,\mathrm{MiB}$ & $58.0\,\mathrm{MiB}$ & $9.1\,\mathrm{s}$ ($42.0\,\mathrm{s}$ cal.) & Yes / Yes & $0.631$ & $0.629$ \\
B3 Jurkat & $1{,}010 \times 2{,}000$ ($19.1\mathrm{M}$) & $72.7\,\mathrm{MiB}$ & $57.6\,\mathrm{MiB}$ & $8.4\,\mathrm{s}$ ($43.1\,\mathrm{s}$ cal.) & Yes / Yes & $0.498$ & $0.496$ \\
\midrule
Systema Adamson (s1) & $54 \times 5{,}060$ ($0.58\mathrm{M}$) & $2.2\,\mathrm{MiB}$ & $9.2\,\mathrm{MiB}$ & $0.17\,\mathrm{s}$ & Yes / Yes & $0.482$ & $0.482$ \\
Systema Norman (s1) & $68 \times 5{,}045$ ($0.72\mathrm{M}$) & $2.8\,\mathrm{MiB}$ & $11.7\,\mathrm{MiB}$ & $0.23\,\mathrm{s}$ & Yes / Yes & $0.363$ & $0.363$ \\
Systema RPE1 (s1) & $951 \times 5{,}700$ ($6.69\mathrm{M}$) & $25.5\,\mathrm{MiB}$ & $24.7\,\mathrm{MiB}$ & $5.60\,\mathrm{s}$ & Yes / Yes & $0.417$ & \textbf{0.425} \\
Systema K562 (s1) & $1{,}223 \times 5{,}848$ ($8.57\mathrm{M}$) & $32.7\,\mathrm{MiB}$ & $25.3\,\mathrm{MiB}$ & $11.19\,\mathrm{s}$ & Yes / Yes & $0.365$ & \textbf{0.376} \\
\bottomrule
\end{tabular}%
}
\end{table}

\section{Algorithmic Details}
\label{app:spec}
\enlargethispage{14pt}
\vspace{-4pt}

\textbf{Sign canonicalization, transport views, and reliability observables.} Every singular or eigenvector column $\mathbf{v}_k$ is sign-fixed by $\operatorname{sign}(v_{p_k, k})$ at $p_k = \arg\max_i |v_{i, k}|$. In \texttt{fit\_transport}, missing donor entries are mean-imputed per gene; centered slots $\mathbf{A}_{c,i,d} = \mathbf{X}_{i,d} - \bar{\mathbf{X}}_{\cdot,d}$ feed per-gene $(D \times D)$ ridge ($0.25\,\mathbf{I}_D$) plus rank-$128$ residual SVD ridge ($\lambda_{\mathrm{slot}}=25$). Concatenated slot features $[m_{i,d}\mathbf{A}_{c,i,d}/\sigma_{\mathrm{slot}},\, 0.1\,\mathbf{m}_i]$ (zero-donor vectors zeroed so cosine kNN falls back to $\boldsymbol{\mu}_y$) define linear, cosine, and median-bandwidth RBF Gram matrices, double-centered and scaled by $\tau = \frac{1}{N}\operatorname{tr}(\mathbf{K}_c)$ before adding $0.14\,\mathbf{K}_{\mathrm{bio}}$. The single-threaded spectral GELU MLP ($128 \to 256 \to 128$, zero-init output, inverse-squared-norm sample weights, AdamW $\mathrm{lr}=10^{-3}$, weight decay $0.05$, dropout $0.10$, $5$ batches/epoch, $200$ epochs, snapshots $30/80/200$) predicts rank-$128$ residuals around \texttt{krr\_lin\_a1} and stacks via SLSQP ($\mathrm{ftol}=10^{-12}$); rank-$64$ donor projections in Procrustes kNN use ZCA whitening ($\max(\lambda_k, 10^{-5})^{-1/2}$). \texttt{ReliabilityHead} refits the entire transport predictor inside each outer 5-fold training complement and extracts seven query features from the held fold's inference path: $\|\hat{\boldsymbol{\delta}}_q\|_2$, $\operatorname{log1p}(\|\hat{\boldsymbol{\delta}}_q\|_2)$, $1 - \cos(\hat{\boldsymbol{\delta}}_q - \bar{\hat{\delta}}_q\mathbf{1},\, \boldsymbol{\mu}_y - \bar{\mu}_y\mathbf{1})$, observed donor fraction $\frac{1}{D}\sum_d m_{q,d}$, mean pairwise cosine among observed donor shifts ($0.25$ if $1$ donor, $0$ if $0$), mean pairwise cosine across base heads, and $\operatorname{log1p}(\text{STRING neighbor mass})$.

\textbf{Censored-diagonal \emph{trans} KRR, target clamping, and combinatorial bases.} In \texttt{fit\_unseen}, starting from $\mathbf{B} = \mathbf{G}^{-1}(\mathbf{Y} - \mathbf{1}\boldsymbol{\mu}_{y,\mathrm{trans}}^\top)$ with $\mathbf{G} = \mathbf{K}_w + \alpha^*\mathbf{I}$, each readout column $c = j_i$ targeted by rows $\mathcal{I}_c$ ($|\mathcal{I}_c| < N_{\mathrm{fit}}$, excluded from $\mu_{y,\mathrm{trans},c}$) is projected by $\mathbf{B}_{\mathrm{trans},\cdot,c} = \mathbf{B}_{\cdot,c} - \mathbf{G}^{-1}_{\cdot,\mathcal{I}_c}(\mathbf{G}^{-1}_{\mathcal{I}_c,\mathcal{I}_c})^{-1}\mathbf{B}_{\mathcal{I}_c,c}$ (enforcing $\mathbf{B}_{\mathrm{trans},\mathcal{I}_c,c} = \mathbf{0}$) prior to rank-$128$ SVD. In \texttt{predict\_unseen} and \texttt{predict\_combinatorial}, on-target column $j_q$ is clamped via $\mathcal{T}_{\mathrm{fit}}$ medians:
\begin{equation}
  \hat{\mu}_{q, j_q} =
  \begin{cases}
    \max\!\left(c_{j_q} \cdot \operatorname{median}_{i \in \mathcal{T}_{\mathrm{fit}}: c_{j_i} > 0.05}(y_{\mathrm{post},i,j_i}/c_{j_i}),\, 0\right) & \text{if modality = \texttt{crispri}}, \\[1pt]
    \max\!\left(c_{j_q} + \operatorname{median}_{i \in \mathcal{T}_{\mathrm{fit}}}(y_{\mathrm{post},i,j_i} - c_{j_i}),\, 0\right) & \text{if modality = \texttt{crispra}}.
  \end{cases}
  \label{eq:self_pert}
\end{equation}
\vspace{-4pt}
In \texttt{fit\_combinatorial}, setting $\mathbf{r}_g = \hat{\boldsymbol{\delta}}^{\mathrm{oof}}(g) - \bar{\boldsymbol{\delta}}_{\mathrm{single}}$ for unseen partner(s), the 5-term ridge basis ($10^{-2}\mathbf{I}_5$) is $[\boldsymbol{\delta}_s,\, \mathbf{r}_u,\, \operatorname{smax}(\boldsymbol{\delta}_s, \hat{\boldsymbol{\delta}}^{\mathrm{oof}}_u),\, \boldsymbol{\delta}_s \odot \mathbf{r}_u,\, \bar{\boldsymbol{\delta}}_{\mathrm{combo}}]$ for \texttt{combo\_seen1} (seen $s$, unseen $u$) and $[\mathbf{r}_A + \mathbf{r}_B,\, \operatorname{smax}(\mathbf{r}_A, \mathbf{r}_B),\, \mathbf{r}_A \odot \mathbf{r}_B,\, \bar{\boldsymbol{\delta}}_{\mathrm{single}},\, \bar{\boldsymbol{\delta}}_{\mathrm{combo}}]$ for \texttt{combo\_seen0}.

{\sloppy\textbf{Safeguarded Newton--bisection solver.} Let $\Sigma_\bullet = \sum_g \operatorname{expm1}(\bar{C}_{\bullet,g})$ and scale $s_{\mathrm{lib}} = \Sigma_{\mathrm{target}} / \max(\Sigma_{\mathrm{model}}, 10^{-8})$. Whenever $|s_{\mathrm{lib}} - 1| > 10^{-4}$, set $\hat{\mu}'_{q,g} = \operatorname{log1p}(s_{\mathrm{lib}}\operatorname{expm1}(\hat{\mu}_{q,g}))$, form shrunk carriers $b_{c,g} = (\operatorname{expm1}(x_{c,g}))^{g_s}$ ($g_s = 0.20$), and apply Eq.~\ref{eq:poisson_dropout} (adding a $+0.05$ scarce-support fallback if $p_{\mathrm{pos},g}\cdot 0.95M \le \hat{\mu}'_{q,g}$). For $\hat{\mu}'_{q,g} > 10^{-12}$, $18$ vectorized steps match $N_{\mathrm{cells},q}^{-1}\sum_c \min(\operatorname{log1p}(a_g b_{c,g}), M)$ to $\hat{\mu}'_{q,g}$ on $[0,\, a_{\max,g}]$ with upper bound $a_{\max,g} = \operatorname{expm1}(M)/\max(b_{\min,g}, 10^{-12})$, taking Newton steps inside the bracket and bisecting otherwise.\par}

\end{document}